\documentclass[acmsmall,screen,nonacm]{acmart}
\usepackage{amsmath,booktabs,tabularx,multirow}
\usepackage{algorithm,algpseudocode}
\usepackage{flafter,placeins}
\usepackage{tikz}
\usetikzlibrary{arrows.meta,positioning,calc,fit,backgrounds}
\ifdefined\pdfglyphtounicode
  \pdfglyphtounicode{Diamond}{25C7}
\fi
\newcommand{\system}{\textsc{HierarchicalRCA}}
\newcommand{\svcCall}[2]{\operatorname{call}(#1,#2)}
\newcommand{\predicted}[1]{\mathord{\vphantom{#1}\smash[t]{\hat{#1}}}}
\newcommand{\obs}{\mathcal{O}}
\newcommand{\roots}{\mathcal{R}}
\newcommand{\evidence}{\mathcal{E}}
\newcommand{\frontier}{\mathcal{F}}
\newcommand{\symptoms}{\mathcal{S}}
\newcommand{\history}{\mathcal{H}}
\newcommand{\support}{\mathsf{support}}
\newcommand{\contradict}{\mathsf{contradict}}
\newcommand{\unknown}{\mathsf{unknown}}

\ExplSyntaxOn
\cs_new_protected:Npn \showarticletitle #1
  { #1 \regex_match:nnT { \? \Z } {#1} { \peek_meaning_remove:NT . {} } }
\ExplSyntaxOff
\newcommand{\panelheading}[2]{\multicolumn{#1}{@{}l@{}}{\textbf{#2}}\\}
\definecolor{pearlbluefill}{HTML}{D9E7FB}
\definecolor{pearlwarmfill}{HTML}{FFE6CC}

\setcopyright{none}
\acmDOI{}
\acmISBN{}
\acmConference[ISSTA '27]{the 36th ACM SIGSOFT International Symposium on Software Testing and Analysis}{September 7--10, 2027}{Singapore}
\acmYear{2027}
\copyrightyear{2027}
\title[HierarchicalRCA: Joint Diagnosis and Propagation Reconstruction]{HierarchicalRCA: A Multi-Agent Framework for Joint Root-Cause Diagnosis and Fault Propagation Reconstruction}

\author{Jingwei Ye}
\email{jwye@mail.nankai.edu.cn}
\affiliation{%
  \department{College of Cryptology and Cyber Science}
  \institution{Nankai University}
  \city{Tianjin}
  \country{China}
}

\author{Zhi Wang}
\correspondingauthor
\email{zwang@nankai.edu.cn}
\affiliation{%
  \department{College of Cryptology and Cyber Science}
  \institution{Nankai University}
  \city{Tianjin}
  \country{China}
}

\author{Zhiping Li}
\email{lizp@cauc.edu.cn}
\affiliation{%
  \department{Information Security Evaluation Center}
  \institution{Civil Aviation University of China}
  \city{Tianjin}
  \country{China}
}

\author{Ge Chu}
\email{gechu@runjian.com}
\affiliation{%
  \department{Research Department}
  \institution{Runjian Co., Ltd.}
  \city{Nanning}
  \country{China}
}

\author{Chenbin Su}
\email{champion.su@mail.nankai.edu.cn}
\affiliation{%
  \department{College of Cryptology and Cyber Science}
  \institution{Nankai University}
  \city{Tianjin}
  \country{China}
}

\author{Chunbo Liu}
\email{luchamber@163.com}
\affiliation{%
  \department{Information Security Evaluation Center}
  \institution{Civil Aviation University of China}
  \city{Tianjin}
  \country{China}
}

\author{Zhaojun Gu}
\email{zjgu@cauc.edu.cn}
\affiliation{%
  \department{Information Security Evaluation Center}
  \institution{Civil Aviation University of China}
  \city{Tianjin}
  \country{China}
}

\renewcommand{\shortauthors}{Ye et al.}

\begin{abstract}
A fault in one microservice can delay requests and disrupt jobs across several other services. Identifying the faulty service alone leaves operators to determine which symptoms it explains and how the fault spread. Conversely, an agent can recover much of the propagation graph yet misidentify the underlying fault.

We present \system, a hierarchical multi-agent framework for joint diagnosis. Given metrics, traces, and logs, it identifies each faulty service and its fault type while reconstructing a directed propagation subgraph. A Seed Agent proposes candidate origins. L1 Agents investigate them in parallel, keeping unexplored branches available for follow-up. Independent L2 Agents examine the evidence for the origin, fault type, and direction of each proposed hop. A Meta Agent compares the paths against the observed symptoms and directs further investigation. A Synthesis Agent combines recorded paths while preserving intermediate hops. The system replays the cited queries to check that the observations are retrievable.

We introduce Root-Gated Node F1 and Edge F1, which credit graph overlap only on incidents where the predicted root services and fault types match the reference diagnosis exactly. We evaluate \system\ on 455 incidents across three microservice systems. Across all four language model backbones, it achieves higher exact match and root-gated graph scores than both general-purpose agents. On DeepSeek~4.1 Flash, it achieves 47.91\% exact match and 51.76\% root-cause F1. On the 437 incidents with annotated propagation edges, it achieves 37.73\% Root-Gated Edge F1.
\end{abstract}
\ccsdesc[500]{Software and its engineering~Software reliability}
\ccsdesc[300]{Computing methodologies~Causal reasoning and diagnostics}
\keywords{root cause analysis, fault propagation reconstruction, microservices, LLM-based multi-agent systems, root-gated evaluation}
\begin{document}
\maketitle
\section{Introduction}
\label{sec:introduction}
In modern microservice systems, a single request may traverse dozens of loosely coupled services~\cite{yang2026gleaner}. A delay in one service can cause its callers to wait, retry, or time out. When several services raise alarms, on-call site reliability engineers (SREs) must identify the fault, determine which requests it affects, and decide how to mitigate it~\cite{xu2025openrca}. Automated root cause analysis (RCA) helps narrow this search. Statistical, graph-based, and causal methods rank candidate components using anomalies and dependencies~\cite{lee2023eadro,yu2023nezha,pham2024baro,yao2024coe,xie2026tvdiag,pham2026torai,li2026tcrca}. Agents based on large language models (LLMs) can query telemetry and refine diagnostic hypotheses as they gather evidence~\cite{chen2024rcacopilot,zhang2024mabc,tian2026gala,zhang2026amerrcl,zhang2026specrca,huang2026opslens}.

Public benchmarks~\cite{xu2025openrca,pham2025rcaeval,chen2025aiopslab} reveal how difficult it is to identify a fault. On OpenRCA, the best-performing LLM agent in the study by Xu et al.~\cite{xu2025openrca} answered only 11.34\% of diagnostic queries fully and correctly. Evaluating service localization under realistic fault propagation, Fang et al.~\cite{fang2026rethinking} report a mean Top@1 accuracy of 0.21 across 11 RCA methods. In a subsequent study on OpenRCA~2.0, Fang et al.~\cite{fang2026openrca2} find that 11 LLMs achieve a mean exact match of 20.7\% when required to identify the complete set of faulty services and their fault types.
Even a correct service name leaves an operator with questions about the extent of the failure.

\begin{figure}[!b]
\centering
\includegraphics[trim={0bp 2.0bp 0bp 1.8bp},clip,width=0.94\linewidth]{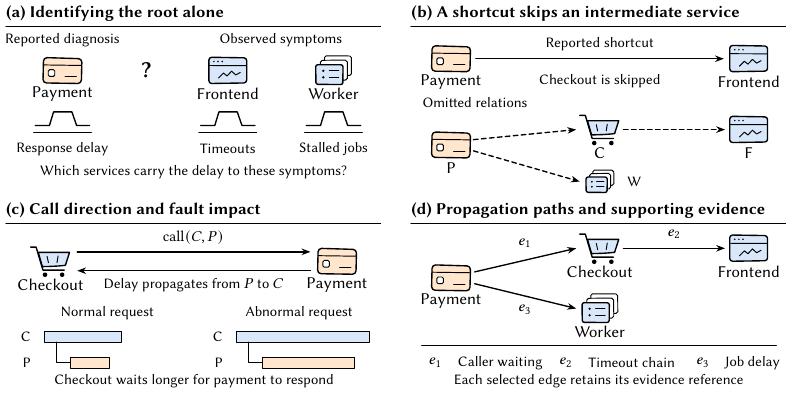}
\caption{Illustrative payment-delay incident ($P\to C\to F$ and $P\to W$): (a) root-only diagnosis leaves symptoms unexplained; (b) shortcut and missing-branch omissions; (c) call vs.\ impact direction from paired spans; (d) complete evidence-backed propagation graph.}
\Description{Four panels read left to right across two rows. The upper left places a payment-delay diagnosis beside frontend timeouts and stalled worker jobs, each with a schematic anomaly curve. The upper right contrasts a payment-to-frontend shortcut with the missing checkout intermediary and worker branch. The lower left compares paired checkout and payment spans for normal and abnormal requests, showing that checkout calls payment while the delay propagates from payment to checkout. The lower right connects payment to checkout and worker, then checkout to frontend, with an illustrative evidence reference on each edge.}
\label{fig:motivation}
\end{figure}

In Figure~\ref{fig:motivation}(d) (starting from the ground-truth view), a delay at \emph{payment} ($P$) spreads through \emph{checkout} ($C$) to \emph{frontend} ($F$) and separately stalls jobs at \emph{worker} ($W$). Reporting only \emph{payment} (Figure~\ref{fig:motivation}(a)) leaves two questions: how did the delay cause \emph{frontend} timeouts, and do the stalled jobs belong to the same incident?

Figure~\ref{fig:motivation}(b) illustrates two omissions. A shortcut $P\to F$ skips \emph{checkout} on $P\to C\to F$ (top). Missing the parallel branch $P\to W$ leaves the stalled jobs unexplained (bottom).

Even with the right services, an agent can reverse an edge. In Figure~\ref{fig:motivation}(c), \emph{checkout} calls \emph{payment} ($\svcCall{C}{P}$). If a surge of requests from \emph{checkout} overloads \emph{payment}, impact follows $C\to P$, even if \emph{payment} appears more anomalous. If \emph{payment} itself slows down, \emph{checkout} waits for each reply ($P\to C$). Here, paired spans place \emph{checkout}'s extra wait inside \emph{payment}'s slow processing window, supporting $P\to C$. Figure~\ref{fig:motivation}(d) links this hop ($e_1$), the timeout at $F$ ($e_2$), and the \emph{worker} branch ($e_3$) to their supporting observations.

\looseness=-1 Root-cause identification and propagation recovery can disagree in either direction. Fang et al.~\cite{fang2026openrca2} describe an \emph{ungrounded diagnosis} as one in which an agent identifies at least one correct root service but reports no path from a correct root to an alarm. Conversely, an agent can recover both paths in Figure~\ref{fig:motivation}(d) yet misidentify the fault type at \emph{payment}. We therefore study \emph{joint root-cause diagnosis and fault propagation reconstruction}. For each incident, we seek the faulty services, their fault types, and a directed propagation subgraph with evidence for each hop.
Recent work explores path validation and propagation reconstruction~\cite{chen2025proalert,zhang2026lagrca,li2026tcrca,zheng2024mulan}, error and trace-based fault tracing~\cite{pu2025errorprism,li2024exchain,li2025coca,zhang2024tracecontrast,wang2025trafaultdia}, and LLM- or multi-agent investigation~\cite{tian2026gala,zhang2026amerrcl,zhang2026specrca,huang2026opslens,luo2026opsagent,zhang2026rclagent,roy2024exploring,pei2025flowofaction,yu2025triangle,gao2026rcaflow,lyu2026hero,xie2026foundroot}. Analyses of agent trajectories still reveal omitted evidence, misinterpreted observations, and unsupported conclusions~\cite{lu2026trajectory,cemri2025mast,zhang2025whowhen}. Three challenges arise in producing and evaluating a joint diagnosis.

\paragraph{Challenge 1. Covering parallel branches and intermediate hops.}
Most RCA agents stop after explaining one prominent alarm. Tracing $P\to C\to F$ can therefore leave $P\to W$ unexplored. Even if an agent finds both branches, summarizing its investigation can collapse $P\to C\to F$ into $P\to F$. Agents must pursue unexplained symptoms and preserve intermediate hops in the final graph.

\paragraph{Challenge 2. Identifying the origin, fault type, and direction of impact.}
Queuing and retries can make affected services appear more anomalous than the origin~\cite{fang2026rethinking}. Network delay and resource saturation can cause similar timeouts but call for different remedies. As Figure~\ref{fig:motivation}(c) illustrates, call direction alone cannot establish impact direction. Each claim needs separate evidence whenever a path changes.

\paragraph{Challenge 3. Evaluating root causes and propagation jointly.}
Existing protocols score root-cause accuracy and propagation quality separately~\cite{fang2026openrca2}. Path Reachability (PR) requires one path from a correct root service to an alarm. Its typed variant ($\mathrm{PR}^{\mathrm{HIT}}$) also requires the correct fault type there. Both can pass with an entire branch missing. Node F1 and Edge F1 measure graph overlap but can be high for a wrong diagnosis. How often does an agent identify the complete set of root causes and recover their propagation \emph{in the same incident}?

We present \system, a hierarchical multi-agent framework that analyzes metrics, traces, and logs (Section~\ref{sec:method}). The Seed Agent identifies symptoms and candidate origins, and parallel L1 Agents trace association-guided paths while retaining unexplored branches (Section~\ref{sec:frontier}). To curb confirmation bias, each path is paired with an independent, read-only L2 Agent in a fresh context (Section~\ref{sec:review}). Inspired by Pearl's distinction between association and intervention~\cite{pearl2019seven}, it moves beyond co-occurrence on recorded telemetry to test the origin, fault type, and each hop's direction separately, returning targeted feedback to the L1 Agent instead of silently altering the path and auditing every revision before submission. The Meta Agent directs follow-ups on unexplained symptoms (Section~\ref{sec:meta}), while the Synthesis Agent merges supported paths with intermediate hops intact and the system replays cited SQL queries (Section~\ref{sec:synthesis}).

We evaluate \system\ on 455 incidents across three OpenRCA~2.0 systems~\cite{openrca2dataset,fang2026openrca2}, including 437 with annotated propagation edges. On MiniMax-M3, \system\ leads the domain-specific RCA agents on every applicable metric. Across all four backbones, it outperforms Deep Research and adapted Claude Code in exact match (EM) and both root-gated graph scores. On DeepSeek~4.1 Flash, \system\ achieves higher EM (47.91\% vs.\ 29.23\%) and RG-Edge F1 (37.73\% vs.\ 26.11\%) than Claude Code despite lower un-gated Edge F1 (76.73\% vs.\ 78.02\%).

This paper makes three contributions.
\begin{itemize}
\item \textbf{A hierarchical framework for joint diagnosis.} \system\ identifies faulty services and their fault types together with an evidence-backed propagation subgraph that explains symptoms across services (Figure~\ref{fig:motivation}(d)).
\item \textbf{Propagation coverage and directional accuracy.} Unexplained symptoms guide parallel exploration. Reconstruction preserves intermediate hops. Independent review tests competing explanations for the origin, fault type, and direction of impact (Figure~\ref{fig:motivation}(b)--(c)).
\item \textbf{Root-gated evaluation and empirical findings.} Our Root-Gated (RG) Node F1 and Edge F1 credit graph overlap only for exact service--fault-type sets (Section~\ref{sec:eval-scoring}). Our decomposition exposes a key flaw in conventional Edge F1: across all four backbones, over half of its score comes from wrong root diagnoses. \system\ leads all domain-specific RCA agents on MiniMax-M3 and beats both general-purpose agents in EM and root-gated scores on every backbone. On GLM-5.3-Flash, coverage maintenance and independent L2 Agent review cut branch omissions and direction errors, lifting RG-Edge F1 by 9.62 and 7.74 points, respectively. Prefix checks eliminate missing-prefix edges, and \system\ produces far fewer shortcuts than deterministic call-graph controls.
\end{itemize}

\section{Problem Formulation}
\label{sec:problem}

Let $\mathcal{V}$ denote the services and $\mathcal{K}$ the fault types, such as network delay and resource exhaustion. Each incident supplies telemetry $\obs=(M^n,T^n,L^n,M^a,T^a,L^a)$: metrics, traces, and logs from normal ($n$) and abnormal ($a$) windows. Agents obtain service names and time bounds from $\obs$. Only the evaluator sees ground-truth labels.

Given $\obs$, we predict a root-cause set $\predicted{\roots}\subseteq\mathcal{V}\times\mathcal{K}$ and a directed propagation subgraph $\predicted{G}=(\predicted{V},\predicted{E})$. Hats denote predictions. Each pair $(r,k)$ identifies a root service and fault type. Each edge $(u,w)\in\predicted{E}$, written $u\to w$, hypothesizes that an anomaly at service $u$ contributes to a symptom at service $w$.

The nodes comprise all reported root services and both endpoints of each edge.
\[
\predicted{V} =
 \{r\in\mathcal{V}\mid \exists\, k\in\mathcal{K},\ (r,k)\in\predicted{\roots}\}
 \ \cup\ \bigcup_{(u,w)\in\predicted{E}}\{u,w\}.
\]
Thus, a reported root remains in $\predicted{V}$ even if the agent predicts no edges. Paths may branch, converge, or start at different services. Their union may contain cycles or disconnected components.

We write $\svcCall{u}{w}$ when $u$ calls $w$. A slow callee can delay its caller ($w\to u$), whereas excessive requests can overload the callee ($u\to w$). \system\ links each reported root and edge to queries over $\obs$ that retrieve supporting observations.

\section{The HierarchicalRCA Method}
\label{sec:method}

\subsection{Overview and Formal State Model}
\label{sec:overview}
\begin{figure}[!t]
\centering
\includegraphics[trim={0bp 1.5bp 0bp 1.5bp},clip,width=0.90\linewidth]{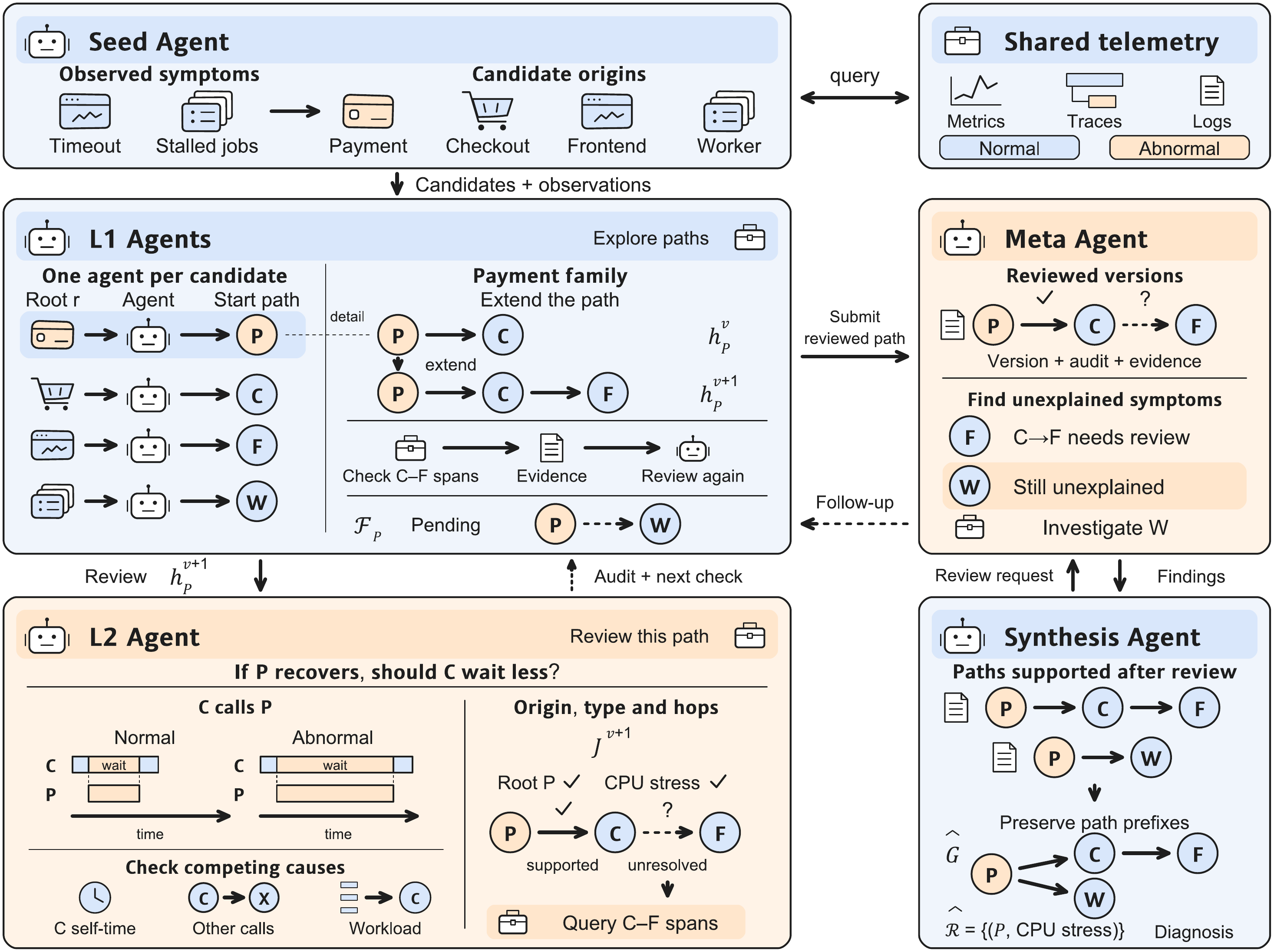}
\caption{Overview of \system\ on the payment incident (Figure~\ref{fig:motivation}). The Synthesis Agent merges confirmed follow-up hops; $X$ is another callee of $C$, and span lengths are illustrative.}
\Description{Seed proposes four candidates for parallel investigation. The payment investigation illustrates a path extension and a pending branch to worker. L2 examines caller and callee spans, local time, other calls, and workload. It asks for additional checkout and frontend spans. Meta requests a worker follow-up. Synthesis combines the two paths after follow-up and can refer open questions back to Meta.}
\label{fig:architecture}
\end{figure}

Figure~\ref{fig:architecture} presents the overall architecture of \system\ on the payment incident (Figure~\ref{fig:motivation}). From shared telemetry, the Seed Agent proposes candidate roots, while parallel L1 Agents trace paths and keep pending branches open. Independent L2 Agents verify each path's root, fault type, and hop directions separately. The Meta Agent checks incident-wide coverage and dispatches follow-ups, and the Synthesis Agent merges supported paths with intact prefixes into $\predicted{\roots}$ and $\predicted{G}$.

Agents share a model and tool call budget $B$ and an investigation state $\Sigma=(\evidence,\symptoms,\{\frontier_r\},\history)$. The evidence pool $\evidence$ stores queries and results, $\symptoms$ lists symptoms to explain, and each candidate root $r$ has a \emph{frontier} $\frontier_r$ of pending branches. Each role sees relevant records from the history $\history$, which retains path revisions, L2 Agent audits, L1 Agent submissions, and Meta Agent follow-ups. Table~\ref{tab:notation} lists agent symbols ($\alpha$ by role) and actions.

Each L1 Agent keeps a separate \emph{path chain} for each line of investigation, so paths to \emph{frontend} and \emph{worker} can change independently. The pair $(c,v)$ identifies chain $c$ and its revision $v$, numbered from zero.

For a fixed chain rooted at $r$, hypothesis $h_r^v$ records target symptom $\tau$, path $\mathcal{P}^v$, diagnosis $d^v=(r,k^v)$, and cited evidence $A^v\subseteq\evidence$. The path lists services $s_i$ in propagation order, with $s_0=r$ and $0\le i\le m$ for $m$ hops.
\begin{equation}
 h_r^v=(r,\tau,\mathcal{P}^v,d^v,A^v),\quad
 \mathcal{P}^v=(s_0,s_1,\ldots,s_m),\quad
 E(\mathcal{P}^v)=\{(s_{i-1},s_i)\mid 1\le i\le m\}.
\label{eq:hypothesis}
\end{equation}
During investigation, $\bot$ denotes a value that has yet to be assigned. Thus $\tau\in\symptoms\cup\{\bot\}$ and $k^v\in\mathcal{K}\cup\{\bot\}$. The final diagnosis requires a fault type for every reported root.

Extending $P\to C$ to $P\to C\to F$ requires a new audit while the branch to $W$ remains pending. $J^v$ denotes the latest L2 Agent audit of revision $v$ in this chain and is empty ($\varnothing$) until its first audit. History retains all audits.

\begin{table}[!t]
\centering
\caption{Notation and agent actions. A star ($\star$) marks roles that can issue new telemetry queries.}
\label{tab:notation}
\footnotesize
\setlength{\tabcolsep}{3pt}
\begin{tabularx}{\linewidth}{@{}p{.10\linewidth}>{\raggedright\arraybackslash}X@{\hspace{12pt}}p{.10\linewidth}>{\raggedright\arraybackslash}X@{}}
\toprule
\panelheading{4}{(a) Core notation}
\textbf{Symbol} & \textbf{Meaning} & \textbf{Symbol} & \textbf{Meaning} \\
\midrule
$\mathcal{V}$ & Set of services & $\mathcal{K}$ & Set of fault types \\
$\obs$ & Incident telemetry & $B$ & Budget for model and tool calls \\
$\predicted{\roots}$ & Predicted service--fault-type pairs & $\predicted{G}$ & Predicted propagation subgraph \\
$\predicted{V},\predicted{E}$ & Predicted nodes and edges & $\bot$ & Unassigned symptom or type \\
$\svcCall{u}{w}$ & Service $u$ calls service $w$ & $u\to w$ & Fault impact from $u$ to $w$ \\
\addlinespace[1.5pt]
$\Sigma$ & Shared investigation state & $\history$ & Investigation history \\
$\evidence$ & Shared evidence pool & $\symptoms$ & Observed symptoms \\
$r$ & Candidate root service & $\frontier_r$ & Pending branches for $r$ \\
\addlinespace[1.5pt]
$c$ & Path chain & $v$ & Revision number within $c$ \\
$h_r^v$ & Path hypothesis at revision $v$ & $\tau$ & Target symptom of the chain \\
$s_i$ & Service at path position $i$ & $m$ & Number of hops \\
$\mathcal{P}^v$ & Ordered services on the path & $E(\mathcal{P}^v)$ & Proposed impact edges on the path \\
$d^v$ & Proposed diagnosis $(r,k^v)$ & $k^v$ & Proposed fault type \\
$A^v$ & Evidence cited for the hypothesis & $J^v$ & Latest L2 audit of this revision \\
\end{tabularx}
\par
\begin{tabularx}{\linewidth}{@{}p{.10\linewidth}p{.10\linewidth}>{\raggedright\arraybackslash}X@{}}
\cmidrule{1-3}
\panelheading{3}{(b) Agent roles and control actions}
\textbf{Role} & \textbf{Symbol} & \textbf{Principal control actions} \\
\midrule
Seed$^\star$ & $\alpha_{\mathrm{seed}}$ & \texttt{propose\_seeds} \\
L1$^\star$ & $\alpha_{\mathrm{L1}}(r)$ & \texttt{choose\_symptom, extend, fork, backtrack, review, submit, reseed, stop} \\
L2$^\star$ & $\alpha_{\mathrm{L2}}(c)$ & \texttt{audit} \\
Meta & $\alpha_{\mathrm{meta}}$ & \texttt{followup, conclude} \\
Synthesis & $\alpha_{\mathrm{syn}}$ & \texttt{request\_original\_objects, request\_meta\_review, submit\_answer} \\
\bottomrule
\end{tabularx}
\end{table}

\subsection{Shared Telemetry and Candidate Root Identification}
Seed, L1, and L2 Agents share $\obs$ and can revisit queries and results in $\evidence$. Metrics reveal changes in request rates, latency, errors, and resource use. Traces locate delays and failures within requests. Logs identify exceptions and timeouts at specific service instances.

Because an anomalous service may be either a fault origin or a propagated victim, the Seed Agent $\alpha_{\mathrm{seed}}$ autonomously invokes telemetry tools across iterative queries to compare normal and abnormal windows over services and call dependencies. Rather than relying on anomaly severity alone, it contrasts each service's local behavior with its incoming and outgoing calls: if \emph{checkout}'s extra latency reflects waiting on \emph{payment}, \emph{payment} becomes a candidate even before its fault type is known. Once evidence supports distinct origins, $\alpha_{\mathrm{seed}}$ stops without padding the candidate set and submits symptoms $\symptoms$, candidates, and cited evidence via \texttt{propose\_seeds} to launch L1 Agents.

\subsection{Branch Coverage through Candidate Families}
\label{sec:frontier}
Path chains rooted at the same candidate $r$ form a \emph{family}. Families run in parallel. Within each family, one L1 Agent $\alpha_{\mathrm{L1}}(r)$ advances one branch at a time and keeps the others on $\frontier_r$. Each chain has its own revision history and paired L2 Agent. It starts at $\mathcal{P}^0=(r)$ with no edges ($m=0$). If the Seed Agent has not set the target symptom $\tau$, the L1 Agent uses its initial observations to select one via \texttt{choose\_symptom} before extending.

Rather than traversing every dependency exhaustively, the L1 Agent runs a ReAct loop~\cite{yao2023react}, using its path, evidence, and prior feedback to autonomously invoke telemetry tools on demand before choosing its next action. Following Level~1 (association) of Pearl's Ladder of Causation~\cite{pearl2019seven}, it inspects callers and callees whose latency, errors, or traffic shift with $\tau$, grounding each hop in an observed call $\svcCall{u}{w}$ and proposing $u\to w$ or $w\to u$ for L2 Agent review (Section~\ref{sec:review}). Guided by what it uncovers, the L1 Agent can \texttt{extend} or \texttt{backtrack} to create a revision, \texttt{fork} a chain from a shared prefix (e.g., from $P$ for stalled jobs at $W$), or \texttt{reseed} when evidence points elsewhere.

Each task on $\frontier_r$ tracks a pending branch, its source revision, and status; the L1 Agent logs new symptoms in $\symptoms$ and revisits a branch only with new evidence. To preserve agent autonomy, the scheduler surfaces prioritized batches (favoring symptom clues or call-behavior shifts), letting the L1 Agent choose a branch or justify deferring it while unbatched tasks stay pending. When the L1 Agent requests \texttt{review}, an uncontested L2 Agent verdict ($\support$ or $\contradict$) closes the task, whereas conflicting, inconclusive, or interrupted reviews leave it open. Because rejecting a hop can still leave a symptom unexplained, the Meta Agent tracks such gaps across families (Section~\ref{sec:meta}).

\subsection{Independent Review of the Origin, Fault Type, and Impact Direction}
\label{sec:review}
While the L1 Agent explores by association, two services can slow down together without delaying each other. Pearl's Level~2 (intervention), $P(y\mid\mathrm{do}(x))$~\cite{pearl2019seven}, asks how $y$ changes when we intervene on $x$. Offline data rules out live intervention, yet inspires the L2 Agent's check. Assuming a proposed hop $u\to w$ is real, the L2 Agent deduces what telemetry across $u$ and $w$ must follow and autonomously queries tools on demand to verify it. Thus, if slow \emph{payment} delays \emph{checkout}, paired spans must show \emph{checkout}'s extra delay awaiting \emph{payment}'s reply, not queuing locally before the call (Figure~\ref{fig:motivation}(c)).

When an L1 Agent requests review of $h_r^v$ (Equation~\ref{eq:hypothesis}), the paired L2 Agent $\alpha_{\mathrm{L2}}(c)$ receives only the hypothesis, cited evidence, review question, and prior audit. Its isolated, read-only context excludes the L1 Agent's reasoning history and prevents path edits. In its own ReAct loop, the L2 Agent autonomously queries telemetry tools on demand to cross-check claims or fill gaps. Its \texttt{audit} returns separate verdicts for the root service ($j_r$), fault type ($j_k$), and each edge ($j_e$):
\begin{equation}
 J^v=\big(j_r,j_k,(j_e)_{e\in E(\mathcal{P}^v)}\big),\qquad
 j_r,j_k,j_e\in\{\support,\contradict,\unknown\}.
 \label{eq:review}
\end{equation}
Separating $j_r$ and $j_k$ lets the L2 Agent confirm a root service while leaving its fault type open. In Figure~\ref{fig:architecture}, a long wait at \emph{checkout} alone cannot separate network delay from slow processing at \emph{payment}; longer \emph{payment} server spans paired with CPU saturation (under stable traffic and downstream call times) support CPU stress, whereas long caller waits with minimal server processing prompt the L2 Agent to query the network path. When the L1 Agent has not yet proposed a type ($k^v=\bot$), the L2 Agent records $j_k=\unknown$.
To evaluate each proposed hop $u\to w$, the L2 Agent directs its ReAct queries through three checks:
\begin{enumerate}
\item \textbf{Mechanism and direction.} The L2 Agent identifies the affected requests or operations and pairs caller and callee spans to locate added delay or trace errors; when server spans are missing, it seeks corroborating signals (such as failed calls and availability drops) rather than equating a missing span with service unavailability.
\item \textbf{Timing.} Comparing the same operations across normal and abnormal windows, the L2 Agent evaluates latency, error, and volume shifts against baseline variation and verifies that the anomaly at $u$ begins no later than the symptom at $w$.
\item \textbf{Competing explanations.} The L2 Agent checks whether a shared workload surge, another dependency, or a local fault at $w$ accounts for the same requests and timing.
\end{enumerate}
Recording the assessed direction, mechanism, and affected operations, the L2 Agent requires abnormal-window evidence to return $\support$, returns $\contradict$ when evidence refutes the claim, or returns $\unknown$ alongside the missing evidence when competing explanations remain unresolved. Moreover, the system verifies the assessed direction: a verdict on $w\to u$ never resolves or automatically reverses $u\to w$; instead, the system logs a direction mismatch, marks $u\to w$ as $\unknown$, and queues $w\to u$ on $\frontier_r$ for separate investigation.

\begin{figure}[!b]
\centering
\includegraphics[trim={0bp 1.75bp 0bp 1.5bp},clip,width=0.92\linewidth]{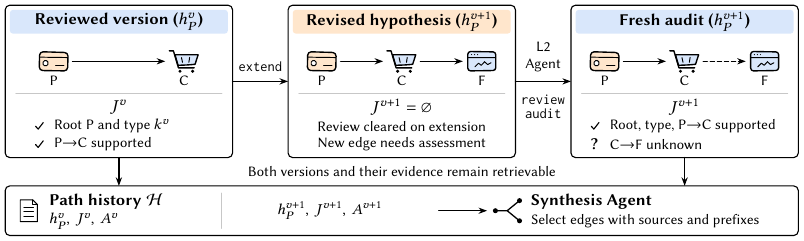}
\caption{Review of two successive path revisions. Extending $P\to C$ to $P\to C\to F$ clears the audit; the fresh audit confirms $P\to C$ while leaving $C\to F$ open, with both versions retained in $\history$.}
\Description{Three states read from left to right. The first is the reviewed payment-to-checkout path. The extend action creates a revision containing frontend and clears the review field. A new L2 audit supports the root, type and payment-to-checkout edge while leaving checkout-to-frontend unknown. Separate downward arrows retain both reviewed versions, judgments and evidence in path history. Synthesis selects edges with recorded sources and path prefixes.}
\label{fig:revision}
\end{figure}

Each audit applies strictly to the examined revision: selecting a target symptom, altering the path, or revising the diagnosis creates $h_r^{v+1}$ and clears the current audit ($J^{v+1}=\varnothing$), while $\history$ retains every earlier hypothesis, evidence set, and audit. For an unchanged prefix whose endpoints, directions, and evidence references still match with no challenging evidence, the L2 Agent can reuse a prior $\support$ verdict. In Figure~\ref{fig:revision}, for example, the L2 Agent supports $P\to C$ yet leaves $C\to F$ unresolved and recommends checking timed-out requests at $F$; once the L1 Agent gathers those spans, a fresh audit on the same revision can confirm $e_2$ (Figure~\ref{fig:motivation}(d)).

\begin{samepage}
An L1 Agent can \texttt{submit} a revision to the Meta Agent only after L2 Agent review, though a reviewed path may still hold unresolved edges---exposing both supported hops and open questions (such as $F$ in Figure~\ref{fig:revision}) for incident-wide triage. If remaining budget precludes another audit, the L1 Agent may submit the last reviewed revision after confirming that later observations do not contradict it, retaining that revision's identifier and audit record.\par
\end{samepage}

\subsection{Incident-Wide Coverage and Targeted Follow-Up}
\label{sec:meta}
Each L2 Agent audits only one path at a time, so even an exhaustive search from a wrong origin can leave symptoms unexplained. The Meta Agent $\alpha_{\mathrm{meta}}$ therefore checks coverage across all candidate families. It reviews current and submitted paths, L2 Agent audits, saved evidence, and batched lists of symptoms ($\symptoms$) and pending branches ($\{\frontier_r\}$). Operating in its own ReAct loop without editing paths or issuing fresh telemetry queries, the Meta Agent replays saved queries whenever records need verification and delegates new telemetry checks to an L1 Agent or the Seed Agent.

\begin{figure}[!t]
\centering
\includegraphics[trim={0bp 9bp 0bp 9bp},clip,width=0.89\linewidth]{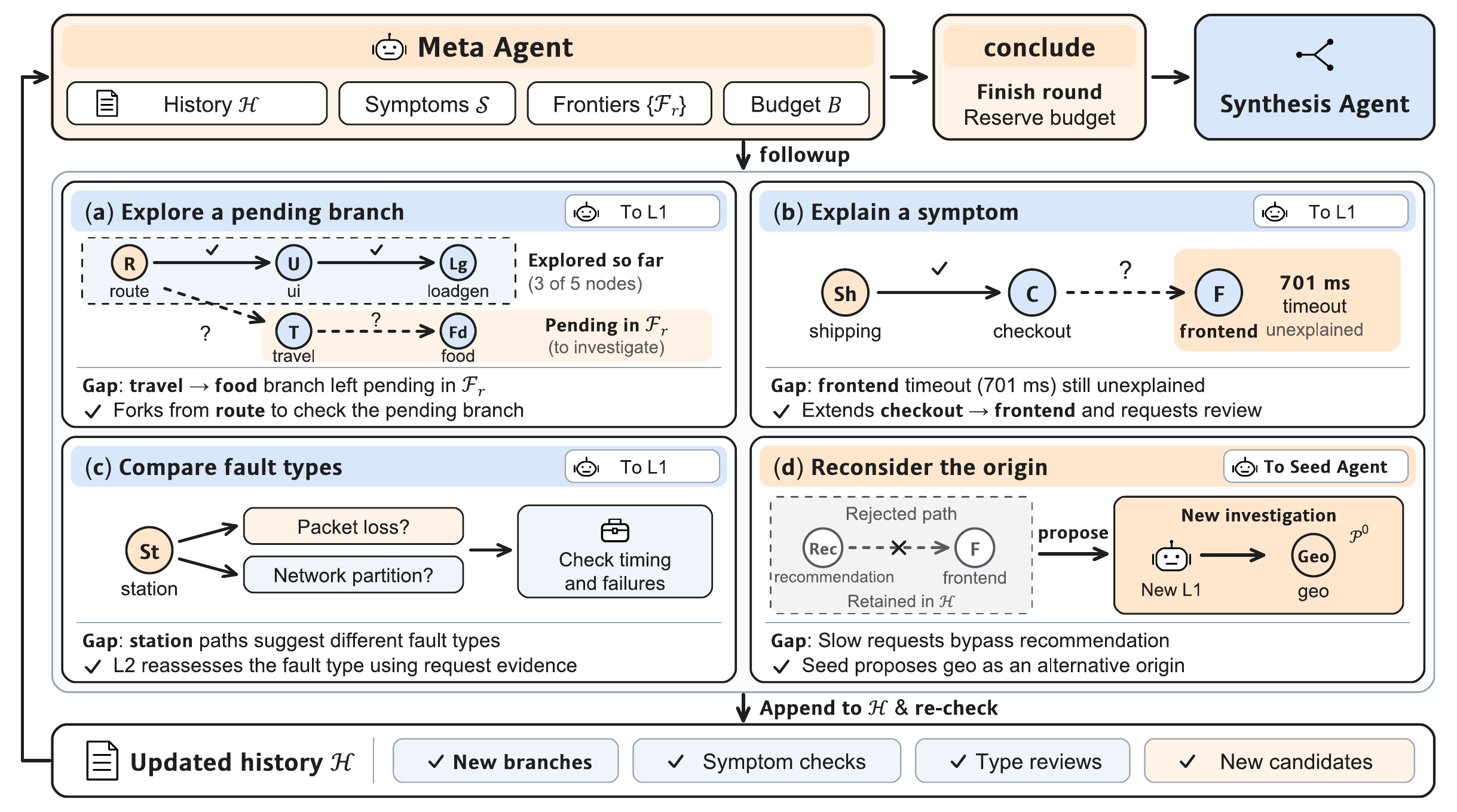}
\caption{Meta Agent follow-up decisions: (a)--(c) dispatching an L1 Agent for a pending branch, unexplained symptom, or competing fault types; (d) calling the Seed Agent while keeping prior chains in $\history$.}
\Description{Meta examines paths, symptoms, frontiers and budget. The four examples illustrate a pending travel branch, an unexplained frontend timeout, competing network fault types, and a rejected path from recommendation to frontend. Meta may send a follow-up to L1, ask Seed to propose a different origin, or pass its findings to Synthesis.}
\label{fig:meta-decisions}
\end{figure}

\looseness=-1 To mark a symptom in $\symptoms$ as explained, the Meta Agent cites a revision whose L2 Agent audit supports the root service. For a local symptom at the root, that audit must cite evidence for the observation. For a symptom on another service, the chain must target that same symptom and carry L2 Agent support on every hop from the root to that service. Matching requires the same service, shared evidence, and---when specified---the same operation, anomaly type, and scope, so one slow operation cannot close an unrelated alert on that service. In our running example (Figures~\ref{fig:motivation}(d) and~\ref{fig:revision}), even after a path reaches $F$, coverage stays incomplete while $C\to F$ is $\unknown$, the stalled jobs at $W$ remain unexplained, or the fault type at $P$ is open.
Weighing open questions that could change the diagnosis against remaining budget, the Meta Agent autonomously dispatches a targeted \texttt{followup} to an L1 Agent for a pending branch, unexplained symptom, or competing fault types, or to the Seed Agent for a new origin (Figure~\ref{fig:meta-decisions}). In Figure~\ref{fig:architecture}, the \emph{payment} L1 Agent checks whether stalled jobs waited on \emph{payment} ($e_3$ in Figure~\ref{fig:motivation}(d)), obtains an L2 Agent audit on a separate $P\to W$ chain, and submits it without reopening the first chain. Each follow-up updates $\history$, and the Meta Agent reassesses coverage.

\looseness=-1 Once the Meta Agent judges coverage sufficient---or needs to reserve remaining budget for synthesis---it invokes \texttt{conclude} to end the round. It hands its branch assessments, explained symptoms, and open questions to the Synthesis Agent, which decides which roots and edges to report.

\subsection{Preserving Branches and Intermediate Steps in Synthesis}
\label{sec:synthesis}
Whereas L2 Agents audit individual paths and the Meta Agent tracks unexplained symptoms, the Synthesis Agent $\alpha_{\mathrm{syn}}$ builds the final diagnosis from the full history $\history$. Because backtracking can drop valid hops, it reviews submitted, superseded, and unfinished paths alike. Without querying new telemetry, it reads a compact history index and retrieves full records on demand via \texttt{request\_original\_objects}. When budget permits and an open question could change a root or edge, it invokes \texttt{request\_meta\_review} (stating the question, prior checks, and affected decision) so the Meta Agent decides whether to follow up (Section~\ref{sec:meta}). The Synthesis Agent then selects typed roots and merges supported branches, including distinct roots in multi-fault incidents.

The Synthesis Agent can use evidence from any branch to identify a root cause, but every reported edge must come from a recorded revision $(c,v)$ backed by investigation or review evidence. An unresolved edge from an earlier or unfinished revision stays eligible once later evidence supports it. To keep a disputed edge, it must answer each conflicting audit with new evidence or show the audits examined different requests or operations. For a direction mismatch, it also needs explicit L2 Agent support for that direction in at least one reviewed revision.

For each selected edge $e$, the Synthesis Agent records its source revision $\operatorname{src}(e)=(c_e,v_e)$ in $\history$ and retrieves the stored path $\mathcal{P}_e$. Let $\operatorname{prefix}(\mathcal{P}_e,e)$ denote the hops preceding $e$ on $\mathcal{P}_e$ (empty for the first hop). It verifies membership in $\mathcal{P}_e$ and enforces \emph{prefix continuity}:
\begin{equation}
 \forall e\in\predicted{E},\qquad
 e\in E(\mathcal{P}_e)\quad\text{and}\quad
 \operatorname{prefix}(\mathcal{P}_e,e)\subseteq\predicted{E}.
 \label{eq:prefix}
\end{equation}
If follow-ups support $C\to F$ and $P\to W$, selecting $C\to F$ from $P\to C\to F$ also requires $P\to C$---even when another chain starts at $C$---blocking the shortcut $P\to F$ in Figure~\ref{fig:motivation}(b). Adding $P\to W$ yields Figure~\ref{fig:motivation}(d), keeping every intermediate hop intact.

Through \texttt{submit\_answer}, the Synthesis Agent backs each reported root and edge with abnormal-window evidence. Before export, the system replays cited SQL queries, requiring a nonempty result per root and edge plus a metric or trace citation per edge. Exporting $\predicted{\roots}$ and $\predicted{G}$ with verified queries and telemetry types grounds every claim in retrievable observations.

\paragraph{Hierarchical separation of scope and authority.}
Rather than crowding exploration, verification, coverage, and graph assembly into one flat loop, \system\ separates what each tier sees and decides. The Seed Agent and L1 Agents explore candidate families over telemetry while holding pending branches in $\frontier_r$ (Challenge~1). Paired L2 Agents inspect one path at a time in a fresh, read-only context, checking roots, fault types, and directions without editing L1 Agent paths (Challenge~2). Above them, the Meta Agent scans all families and symptoms $\symptoms$ to dispatch follow-ups rather than choose the answer. At the top, the Synthesis Agent reads the full history $\history$ to build $\predicted{\roots}$ and $\predicted{G}$ under prefix continuity and SQL replay, returning to the Meta Agent only for decisive gaps. Dividing these roles curbs confirmation bias, preserves multi-hop paths, and grounds every claim. Because correct edges can still accompany a wrong fault type, Section~\ref{sec:eval-scoring} evaluates graph overlap both overall and under an exact-root gate (Challenge~3).

\section{Evaluation}
\label{sec:evaluation}
We answer five research questions: \textbf{(RQ1)}~How does \system\ compare with domain-specific RCA agents (Section~\ref{sec:rq1})? \textbf{(RQ2)}~How does it compare with general-purpose agents across four LLM backbones (Section~\ref{sec:rq2})? \textbf{(RQ3)}~How much Edge F1 comes from misdiagnosed incidents, which root errors cause most of that wrong-root Edge F1, and how often do methods achieve exact roots with accurate graphs (Section~\ref{sec:rq3})? \textbf{(RQ4)}~How do coverage maintenance, independent L2 Agent review, prefix checks, and telemetry-grounded tracing cut propagation errors and lift joint accuracy (Section~\ref{sec:rq4})? \textbf{(RQ5)}~Through trajectory analysis, how do the five agent roles use feedback and saved histories to rule out false leads and build a final diagnosis (Section~\ref{sec:rq5})?

\subsection{Experimental Setup}
\label{sec:eval-setting}
\looseness=-1 \textbf{Dataset and incident population.}
Evaluating root causes and propagation together requires both outcome- and process-level ground truth. Among the benchmarks in Table~\ref{tab:data}(a), only OpenRCA~2.0~\cite{fang2026openrca2} provides both typed root causes and directed service-level propagation edges.\footnote{We used v2.1.0~\cite{openrca2dataset}, the latest public release at the time of our experiments.} Its public release spans $N_o=455$ incidents across three microservice systems (Table~\ref{tab:data}(b)), reflecting diverse real-world failure patterns. Specifically, $N_p=437$ are cascading failures with cross-service propagation edges (\emph{Process}), while 18 stay localized to the root service without cascading and enter only root-cause scoring. Fault multiplicity and topology also vary: 176 incidents carry multiple injected faults (\emph{Multi-injection}), including 18 requiring multiple active roots (\emph{Multi-required}). \emph{Train Ticket} has long REST chains, \emph{OTel Demo} mixes synchronous gRPC with asynchronous Kafka, and \emph{Hotel Reservation} features converging dependencies~\cite{fang2026openrca2}.

\begin{table}[!t]
\centering
\caption{Benchmark annotations, method outputs, and incidents in the OpenRCA~2.0 public release.}
\label{tab:data}
\begingroup
\footnotesize
\setlength{\tabcolsep}{2.0pt}
\setlength{\aboverulesep}{.2ex}
\setlength{\belowrulesep}{.3ex}
\noindent\makebox[\linewidth][l]{\textbf{(a) Benchmarks and evaluated methods}}\par\nobreak\smallskip
\begin{tabular*}{\linewidth}{@{\extracolsep{\fill}}llcc@{\hspace{1.12em}}cc@{}}
\toprule
\multirow{2}{*}[-.3ex]{Group} & \multirow{2}{*}[-.3ex]{Benchmark or method} &
\multicolumn{2}{@{\hspace{.72em}}c@{\hspace{1.12em}}}{\textbf{Outcome-level}} &
\multicolumn{2}{@{\hspace{1.03em}}c@{}}{\textbf{Process-level}} \\
\cmidrule(r{1.12em}){3-4}\cmidrule{5-6}
 & & Root~service & Fault~type & Directed~edges & Edge~SQL \\
\midrule
\multirow[t]{3}{*}{Benchmarks} & OpenRCA~1.0~\cite{xu2025openrca}, RCAEval~\cite{pham2025rcaeval} & $\checkmark$ & $\checkmark$ & $\times$ & N/A \\
 & AIOpsLab~\cite{chen2025aiopslab}, RCABench~\cite{fang2026rethinking}, AIOps2025~\cite{cai2026multidataset} & $\checkmark$ & $\checkmark$ & $\times$ & N/A \\
 & OpenRCA~2.0~\cite{fang2026openrca2,openrca2dataset} & $\checkmark$ & $\checkmark$ & $\checkmark$ & N/A \\
\cmidrule{1-6}
\multirow[t]{2}{*}{\textbf{A.} General-purpose} & Deep Research~\cite{lin2025deepresearch} & $\checkmark$ & $\checkmark$ & $\checkmark$ & $\checkmark$ \\
 & Claude Code (adapted)~\cite{anthropic2026claudecode} & $\Diamond$ & $\Diamond$ & $\Diamond$ & --- \\
\textbf{B.} Path-based RCA & mABC~\cite{zhang2024mabc} & $\checkmark$ & $\checkmark$ & $\checkmark$ & --- \\
\multirow[t]{3}{*}{\textbf{C.} Root-focused RCA} & RCA-agent~\cite{xu2025openrca} & $\checkmark$ & $\checkmark$ & $\Diamond$ & --- \\
 & RCLAgent V2~\cite{zhang2026rclagent} & $\checkmark$ & $\times$ & $\Diamond$ & --- \\
 & OpsAgent (no PPO)~\cite{luo2026opsagent} & $\checkmark$ & $\checkmark$ & $\Diamond$ & --- \\
\textbf{Proposed} & \system & $\checkmark$ & $\checkmark$ & $\checkmark$ & $\checkmark$ \\
\cmidrule{1-6}
\multicolumn{6}{@{}l@{}}{\scriptsize
\makebox[\linewidth][s]{$\checkmark$~Annotated or native\hfill
$\times$~Unavailable\hfill
$\Diamond$~Via adapter\hfill
---~SQL not required\hfill
N/A~Not applicable}}\\
\bottomrule
\end{tabular*}
\par\medskip
\setlength{\tabcolsep}{0pt}
\noindent\makebox[\linewidth][l]{\textbf{(b) Evaluated incidents across three microservice systems}}\par\nobreak\smallskip
\begin{tabular}{@{}w{l}{.20\linewidth}*{4}{w{c}{.20\linewidth}}@{}}
\toprule
System & All & Process & Multi-injection & Multi-required \\
\midrule
Train Ticket & 275 & 269 & 78 & 6 \\
OTel Demo & 32 & 29 & 16 & 0 \\
Hotel Reservation & 148 & 139 & 82 & 12 \\
\cmidrule{1-5}
\textbf{Total} & \textbf{455} & \textbf{437} & \textbf{176} & \textbf{18} \\
\bottomrule
\end{tabular}
\endgroup
\end{table}

\textbf{Baselines and adaptation.}
Table~\ref{tab:data}(a) distinguishes benchmark annotations from method outputs. We group the six LLM agents by how they obtain their diagnoses and propagation edges.
\begin{itemize}
    \item \textbf{A. General-purpose agents.} \emph{Deep Research} adapts ThinkDepth.ai~\cite{lin2025deepresearch} to telemetry investigation~\cite{fang2026openrca2}. We adapt \emph{Claude Code}~\cite{anthropic2026claudecode} by supplying the incident description, telemetry access, and a structured output specification.
    \item \textbf{B. Path-based RCA.} \emph{mABC}~\cite{zhang2024mabc} coordinates seven specialist agents and reports typed root causes and fault paths. We convert each pair of consecutive services on a reported path into a directed edge in path order.
    \item \looseness=-1 \textbf{C. Root-focused RCA.} \emph{RCA-agent}~\cite{xu2025openrca} and \emph{OpsAgent}~\cite{luo2026opsagent} report typed diagnoses. \emph{RCLAgent~V2}~\cite{zhang2026rclagent} ranks services without assigning fault types. Our OpsAgent configuration retains its pretrained metric classifier and disables proximal policy optimization (PPO) and learning from prior incidents. For all three methods, a final readout by the model uses the recorded evidence to infer propagation edges without issuing new telemetry queries. This readout preserves the selected root services (the top-ranked service for RCLAgent~V2). The readout and any output repairs count toward the model-call budget.
\end{itemize}

\textbf{Backbones and investigation limits.}
RQ1 compares \system\ with groups~B and~C on MiniMax-M3. RQ2 compares \system\ with group~A on DeepSeek~4.1 Flash,\footnote{We used \href{https://api-docs.deepseek.com/news/news261017/}{DeepSeek-V4.1-Flash-1017}, the latest Flash release when our experiments began.} MiniMax-M3.1-Flash, MiniMax-M3, and GLM-5.3-Flash. RQ3 analyzes both sets of comparisons, RQ4 conducts controlled mechanism analyses on GLM-5.3-Flash, and RQ5 examines diagnostic trajectories on MiniMax-M3.
Across all experiments, every evaluated agent queries the same normal- and abnormal-window telemetry through its native tool interface under a unified per-incident budget of 200 logical model calls and 400 tool calls. In \system, budget $B$ is shared across roles: the search admits up to four initial candidates and eight in total, ten chains per family, and eight hops per path; the Meta Agent reserves 24 model calls for synthesis when scheduling follow-ups, and the Synthesis Agent may request up to three returns to the Meta Agent.

\subsection{Evaluation Metrics}
\label{sec:eval-scoring}
Root scores cover $N_o$ incidents. Process and joint scores cover the $N_p$ cascading incidents. Invalid or missing predictions score zero. N/A and dashes denote unsupported or unrequired entries.

\textbf{Outcome-level metrics: root-cause accuracy.}
We normalize service names and fault types and match predicted pairs one-to-one to required faults~\cite{fang2026openrca2,openrca2dataset}. \emph{Exact Match (EM)} equals one if every required fault matches with no extra predictions, and zero otherwise. \emph{Precision}, \emph{Recall}, and \emph{F1} credit partial matches (zero F1 if none match). Ignoring types, \emph{AnySvc} checks for at least one required service. \emph{SvcEM} and \emph{Svc F1} apply the same EM and F1 rules to service sets.

\textbf{Process-level metrics: propagation and evidence.}
Comparing $\predicted{G}=(\predicted{V},\predicted{E})$ with $G^*=(V^*,E^*)$, \emph{Node F1} and \emph{Edge F1} measure set overlap on services and directed edges. With no predicted edges, Edge F1 is zero but predicted roots can earn Node F1. \emph{Path Reachability (PR)}~\cite{fang2026openrca2} checks for a directed path from a correct root service to a reference alarm. \emph{PR\textsuperscript{HIT}} also requires the correct type at that root. For Deep Research and \system, \emph{SQL Exec} averages the per-incident fraction of cited SQL queries that execute and return at least one row (zero if absent).

\textbf{Joint evaluation: root-gated metrics.}
Equation~\ref{eq:rootgated} defines \emph{Root-Gated Node F1} and \emph{Root-Gated Edge F1} (RG-NF1 and RG-EF1), crediting graph overlap $Q_i$ only for an exact root diagnosis ($g_i=\mathrm{EM}_i$):
\begin{equation}
\mathrm{RG}\text{-}Q=\frac{1}{N_p}\sum_{i=1}^{N_p}g_iQ_i,
\qquad Q\in\{\mathrm{Node\ F1},\mathrm{Edge\ F1}\}.
\label{eq:rootgated}
\end{equation}
For untyped topology rules in RQ4, \emph{RG-NF1\textsubscript{svc}} and \emph{RG-EF1\textsubscript{svc}} use $g_i=\mathrm{SvcEM}_i$ in Equation~\ref{eq:rootgated}. Let $p$ be the exact-root fraction among $N_p$ incidents, $\overline E$ their overall mean Edge F1, and $\overline E_{g=1}$ the mean on exact-root incidents. For $p>0$, Equation~\ref{eq:rg-decomposition} factors RG-Edge F1 and isolates wrong-root Edge F1:
\begin{equation}
\mathrm{RG\text{-}Edge\ F1}=p\,\overline E_{g=1},
\qquad
\Delta\mathrm{Edge\ F1}=\overline E-\mathrm{RG\text{-}Edge\ F1}.
\label{eq:rg-decomposition}
\end{equation}
Thus RG-Edge F1 multiplies the exact-root rate by the graph quality on solved cases, while $\Delta\mathrm{Edge\ F1}$ captures Edge F1 earned on misdiagnosed incidents, with share $\rho_{\mathrm{wrong}}=\Delta\mathrm{Edge\ F1}/\overline E$ for $\overline E>0$.

\textbf{Wrong-root score decomposition.}
\looseness=-1 We partition misdiagnosed incidents ($\mathrm{EM}_i=0$) into three disjoint sets: exact services with a wrong fault type ($\mathcal{I}_{\mathrm{type}}$: $\mathrm{SvcEM}_i=1$), extra or missing services with at least one hit ($\mathcal{I}_{\mathrm{set}}$: $\mathrm{AnySvc}_i=1,\ \mathrm{SvcEM}_i=0$), and no required service hit ($\mathcal{I}_{\mathrm{miss}}$: $\mathrm{AnySvc}_i=0$). Each set contributes $\Delta_c=\frac{1}{N_p}\sum_{i\in\mathcal{I}_c}E_i$ to mean Edge F1, where $E_i$ is incident $i$'s Edge F1 and $c\in\{\mathrm{type},\mathrm{set},\mathrm{miss}\}$, yielding Equation~\ref{eq:delta-anatomy}:
\begin{equation}
\overline E = \mathrm{RG\text{-}Edge\ F1} + \Delta\mathrm{Edge\ F1},
\qquad
\Delta\mathrm{Edge\ F1} = \Delta_{\mathrm{type}} + \Delta_{\mathrm{set}} + \Delta_{\mathrm{miss}}.
\label{eq:delta-anatomy}
\end{equation}

\textbf{Threshold-free joint-success curve.}
At each Edge F1 cutoff $\tau\in(0,1]$, the empirical \emph{joint-success rate} $S(\tau)$ counts the fraction of incidents with both exact roots and $E_i\ge\tau$ (Equation~\ref{eq:auc-identity}):
\begin{equation}
S(\tau) = \frac{1}{N_p}\sum_{i=1}^{N_p}\mathbb{I}[\mathrm{EM}_i=1 \land E_i\ge\tau],
\qquad
\mathrm{RG\text{-}Edge\ F1} = \int_{0}^{1} S(\tau)\,d\tau.
\label{eq:auc-identity}
\end{equation}
Because $g_i E_i\in[0,1]$, integrating $S(\tau)$ over $(0,1]$ recovers RG-Edge F1 as its exact area without fixing a single cutoff.

\newcommand{\metrichead}[1]{\mbox{#1}}
\newcommand{\mcell}[1]{\begin{tabular}[c]{@{}l@{}}#1\end{tabular}}

\subsection{RQ1: Comparison with Domain-Specific RCA Agents}
\label{sec:rq1}
\label{sec:results}
\textbf{Outcome-level root-cause accuracy.}
Table~\ref{tab:main} compares \system\ with four domain-specific RCA agents on MiniMax-M3. Across all 455 incidents, \system\ reaches 38.46\% EM, more than doubling the runner-up mABC (18.46\%), and locates at least one correct service in 94.29\% of cases (AnySvc). Finding a faulty service alone is much easier than matching exact service--fault-type pairs: RCA-agent hits 67.91\% AnySvc but only 14.95\% EM, while OpsAgent (no PPO) scores 4.84\% EM.

\begin{table}[!b]
\centering
\caption{Root-cause, propagation, and root-gated scores (\%) on MiniMax-M3.}
\label{tab:main}
\footnotesize
\setlength{\tabcolsep}{1.85pt}
\begin{tabular*}{\linewidth}{@{\extracolsep{\fill}}l*{11}{c}@{}}
\toprule
\multirow{2}{*}[-.6ex]{Method} & \multicolumn{5}{c}{\textbf{Outcome} ($N_o=455$)} & \multicolumn{4}{c}{\textbf{Process} ($N_p=437$)} & \multicolumn{2}{c@{}}{\textbf{Root-Gated}}\\
\cmidrule(r){2-6}\cmidrule(lr){7-10}\cmidrule(l){11-12}
 & EM & F1 & Prec. & Rec. & AnySvc & PR & PR\textsuperscript{HIT} & \metrichead{Node F1} & \metrichead{Edge F1} & \metrichead{RG-NF1} & \metrichead{RG-EF1}\\
\midrule
B. mABC & 18.46 & 21.11 & 20.79 & 22.20 & 48.13 & 24.49 & 13.04 & 41.35 & 23.45 & 15.29 & 9.99\\
C1. RCA-agent & 14.95 & 19.65 & 18.66 & 21.87 & 67.91 & 42.79 & 17.16 & 67.55 & 37.63 & 12.70 & 10.57\\
C2. RCLAgent V2 & N/A & N/A & N/A & N/A & 38.90 & 37.30 & N/A & 67.92 & 45.92 & N/A & N/A\\
C3. OpsAgent (no PPO) & 4.84 & 5.13 & 5.05 & 5.27 & 46.37 & 27.00 & 3.89 & 53.16 & 23.81 & 4.17 & 3.15\\
H. \system & \textbf{38.46} & \textbf{42.27} & \textbf{41.72} & \textbf{43.74} & \textbf{94.29} & \textbf{79.18} & \textbf{36.16} & \textbf{83.08} & \textbf{69.66} & \textbf{32.27} & \textbf{26.76}\\
\bottomrule
\end{tabular*}
\end{table}

\textbf{Process-level propagation recovery.}
mABC reports paths during investigation but returns no edges in 274 of 437 cascading incidents. Its mean Edge F1 is 23.45\%. Of the three baselines that infer edges after diagnosis (Section~\ref{sec:eval-setting}), RCLAgent~V2 leads with 45.92\% Edge F1 and 67.92\% Node F1. By tracing branches while verifying roots, \system\ reaches 83.08\% Node F1 and 69.66\% Edge F1, 23.74 points above RCLAgent~V2 on edges.

\textbf{Joint root-and-propagation accuracy.}
\system\ reaches 26.76\% RG-EF1 (over 2.5$\times$ RCA-agent's 10.57\%) and 32.27\% RG-NF1 (over 2.1$\times$ mABC's 15.29\%). RCLAgent~V2 omits fault types and is excluded. Requiring the right fault type lowers PR from 79.18\% to 36.16\% for \system\ and from 42.79\% to 17.16\% for RCA-agent. Even on PR\textsuperscript{HIT}, \system\ more than doubles the best baseline.

\subsection{RQ2: Comparison with General-Purpose Agents Across LLM Backbones}
\label{sec:rq2}
\textbf{Root-cause and joint accuracy across backbones.}
Table~\ref{tab:models}(a) compares Deep Research (DR), adapted Claude Code (CC), and \system\ (H) across four LLM backbones. On every model, \system\ leads both baselines on EM (by 6.59--18.68 percentage points over CC; 11.21--21.32 over DR) and RG-Edge F1 (by 2.70--11.62 over CC; 5.22--16.59 over DR). Stronger backbones also unlock larger gains for \system\ than for general-purpose agents. Moving from the other three models to DeepSeek~4.1 Flash lifts \system\ from 36.26\%--38.46\% to 47.91\% EM and from 26.14\%--28.13\% to 37.73\% RG-Edge F1. Under the same backbone, CC and DR remain below 30\% EM (29.23\% and 26.59\%, respectively). Separating L1 Agent tracing, independent L2 Agent auditing, Meta Agent follow-ups, and Synthesis Agent arbitration turns stronger reasoning directly into more accurate diagnoses.

\begin{table}[!t]
\centering
\caption{Diagnostic results (\%). Bold marks the best score, including ties.}
\label{tab:models}
\label{tab:systems}
\begingroup
\footnotesize
\setlength{\tabcolsep}{0pt}
\setlength{\aboverulesep}{.2ex}
\setlength{\belowrulesep}{.3ex}
\noindent\makebox[\linewidth][l]{\textbf{(a) Diagnostic accuracy and SQL executability across four LLM backbones}}\par\nobreak\smallskip
\begin{tabular}{@{}w{l}{.11\linewidth}w{l}{.113\linewidth}*{3}{w{c}{.06\linewidth}}@{\hspace{.015\linewidth}}*{3}{w{c}{.064\linewidth}}@{\hspace{.015\linewidth}}*{3}{w{c}{.06\linewidth}}@{\hspace{.015\linewidth}}*{3}{w{c}{.06\linewidth}}@{}}
\toprule
\multirow{2}{*}[-.3ex]{Group} & \multirow{2}{*}[-.3ex]{Metric} & \multicolumn{3}{c@{\hspace{.015\linewidth}}}{\textbf{DeepSeek 4.1 Flash}}
 & \multicolumn{3}{c@{\hspace{.015\linewidth}}}{\textbf{MiniMax-M3.1-Flash}}
 & \multicolumn{3}{c@{\hspace{.015\linewidth}}}{\textbf{MiniMax-M3}}
 & \multicolumn{3}{c@{}}{\textbf{GLM-5.3-Flash}}\\
\cmidrule(r{.015\linewidth}){3-5}\cmidrule(r{.015\linewidth}){6-8}\cmidrule(r{.015\linewidth}){9-11}\cmidrule{12-14}
 & & DR & CC & H & DR & CC & H & DR & CC & H & DR & CC & H\\
\midrule
\multirow{5}{*}{\mcell{Outcome\\($N_o{=}455$)}}
 & EM & 26.59 & 29.23 & \textbf{47.91} & 25.05 & 24.62 & \textbf{36.26} & 20.66 & 31.87 & \textbf{38.46} & 25.49 & 25.71 & \textbf{38.02}\\
 & F1 & 32.32 & 31.39 & \textbf{51.76} & 29.68 & 26.81 & \textbf{40.86} & 28.34 & 34.29 & \textbf{42.27} & 31.38 & 30.07 & \textbf{42.42}\\
 & Precision & 31.15 & 31.10 & \textbf{51.17} & 28.64 & 26.56 & \textbf{40.26} & 26.56 & 33.96 & \textbf{41.72} & 30.01 & 29.16 & \textbf{41.72}\\
 & Recall & 34.73 & 31.98 & \textbf{53.08} & 31.98 & 27.47 & \textbf{42.53} & 32.86 & 35.05 & \textbf{43.74} & 34.73 & 31.98 & \textbf{44.07}\\
 & AnySvc & 94.51 & 83.08 & \textbf{94.73} & \textbf{94.95} & 75.38 & 93.85 & \textbf{98.02} & 94.95 & 94.29 & 90.33 & \textbf{94.29} & 92.75\\
\cmidrule{1-14}
\multirow{4}{*}{\mcell{Process\\($N_p{=}437$)}}
 & PR & \textbf{90.16} & 81.69 & 85.58 & \textbf{91.76} & 73.91 & 82.84 & \textbf{94.97} & 91.30 & 79.18 & 83.30 & \textbf{92.45} & 78.03\\
 & \metrichead{Node F1} & \textbf{87.37} & 80.32 & 85.90 & \textbf{89.15} & 70.50 & 82.22 & \textbf{88.16} & 87.16 & 83.08 & 81.94 & \textbf{87.97} & 79.67\\
 & \metrichead{Edge F1} & 75.26 & \textbf{78.02} & 76.73 & \textbf{77.65} & 65.03 & 72.29 & 71.53 & \textbf{76.51} & 69.66 & 64.54 & \textbf{80.01} & 68.00\\
 & \metrichead{SQL Exec} & 97.28 & --- & \textbf{99.84} & 93.51 & --- & \textbf{99.74} & 93.17 & --- & \textbf{98.99} & 96.33 & --- & \textbf{99.31}\\
\cmidrule{1-14}
\multirow{2}{*}{\mcell{Root-Gated\\($N_p{=}437$)}}
 & \metrichead{RG-Node F1} & 23.64 & 26.46 & \textbf{41.78} & 22.98 & 22.21 & \textbf{30.04} & 18.41 & 27.09 & \textbf{32.27} & 23.51 & 24.11 & \textbf{32.45}\\
 & \metrichead{RG-Edge F1} & 21.14 & 26.11 & \textbf{37.73} & 20.92 & 21.57 & \textbf{26.14} & 14.78 & 24.06 & \textbf{26.76} & 21.42 & 22.88 & \textbf{28.13}\\
\bottomrule
\end{tabular}
\par\medskip
\noindent\makebox[\linewidth][l]{\textbf{(b) Root-cause accuracy, typed path reachability, and root-gated scores by system on DeepSeek~4.1 Flash}}\par\nobreak\smallskip
\begin{tabular}{@{}w{l}{.16\linewidth}*{3}{w{c}{.0528\linewidth}}@{\hspace{.012\linewidth}}*{3}{w{c}{.0528\linewidth}}@{\hspace{.012\linewidth}}*{3}{w{c}{.0528\linewidth}}@{\hspace{.012\linewidth}}*{3}{w{c}{.0528\linewidth}}@{\hspace{.012\linewidth}}*{3}{w{c}{.0528\linewidth}}@{}}
\toprule
\multirow{2}{*}[-.3ex]{System} & \multicolumn{3}{c@{\hspace{.012\linewidth}}}{\textbf{EM}}
 & \multicolumn{3}{c@{\hspace{.012\linewidth}}}{\textbf{F1}}
 & \multicolumn{3}{c@{\hspace{.012\linewidth}}}{\textbf{PR\textsuperscript{HIT}}}
 & \multicolumn{3}{c@{\hspace{.012\linewidth}}}{\textbf{RG-Node F1}}
 & \multicolumn{3}{c@{}}{\textbf{RG-Edge F1}}\\
\cmidrule(r{.012\linewidth}){2-4}\cmidrule(r{.012\linewidth}){5-7}\cmidrule(r{.012\linewidth}){8-10}\cmidrule(r{.012\linewidth}){11-13}\cmidrule{14-16}
 & DR & CC & H & DR & CC & H & DR & CC & H & DR & CC & H & DR & CC & H\\
\midrule
Train Ticket & 25.82 & 27.27 & \textbf{51.27} & 32.27 & 28.18 & \textbf{54.97} & 33.09 & 28.25 & \textbf{52.04} & 24.32 & 26.34 & \textbf{44.41} & 20.38 & 24.95 & \textbf{38.32}\\
OTel Demo & 18.75 & 25.00 & \textbf{37.50} & 29.17 & 33.33 & \textbf{45.31} & 24.14 & \textbf{27.59} & \textbf{27.59} & 13.10 & 18.39 & \textbf{31.64} & 12.64 & 17.24 & \textbf{28.62}\\
Hotel Reservation & 29.73 & 33.78 & \textbf{43.92} & 33.11 & 36.94 & \textbf{47.18} & 28.06 & 35.97 & \textbf{44.60} & 24.52 & 28.37 & \textbf{38.81} & 24.39 & 30.22 & \textbf{38.47}\\
\bottomrule
\end{tabular}
\endgroup
\end{table}

\textbf{Consistency across microservice systems.}
On DeepSeek~4.1 Flash, \system\ leads both baselines in EM, F1, RG-Node F1, and RG-Edge F1 on all three systems (Table~\ref{tab:systems}(b)). Its EM and RG-Edge F1 reach 51.27\% and 38.32\% on Train Ticket, 43.92\% and 38.47\% on Hotel Reservation, and 37.50\% and 28.62\% on OTel Demo, where it ties CC at 27.59\% PR\textsuperscript{HIT}.

\textbf{Evidence grounding via SQL executability.}
\system\ replays cited SQL before export (Section~\ref{sec:synthesis}). Its SQL Exec exceeds DR's on every backbone (98.99\%--99.84\% vs.\ 93.17\%--97.28\%, Table~\ref{tab:models}(a)). CC requires no SQL citations.

\textbf{Why un-gated graph scores and joint scores diverge.}
Table~\ref{tab:models}(a) shows an apparent reversal: a general-purpose agent leads un-gated PR, Node F1, and Edge F1 on every backbone, yet \system\ wins RG-Node F1 and RG-Edge F1 on every backbone. On DeepSeek~4.1 Flash, CC edges ahead on Edge F1 (78.02\% vs.\ 76.73\%) and DR leads on Node F1 (87.37\% vs.\ 85.90\%). Yet \system\ leads both by 11.62--16.59 points on RG-Edge F1 (37.73\% vs.\ 26.11\% CC and 21.14\% DR). This reversal reflects a clear design trade-off. General-purpose agents can emit broad propagation graphs without per-hop independent auditing, lifting un-gated overlap even while their low EM (20.66\%--31.87\%) leaves most graphs tied to wrong roots. In contrast, \system\ enforces strict verification. L2 Agents independently audit each root, fault type, and impact direction. Meanwhile, the Synthesis Agent enforces continuous verified prefixes (Equation~\ref{eq:prefix}), blocks unresolved direction conflicts, and replays cited SQL. Trimming weakly supported edges makes un-gated scores slightly more conservative, but yields far more accurate roots (36.26\%--47.91\% EM) and trustworthy root-gated graphs.

\subsection{RQ3: Joint Diagnostic Accuracy}
\label{sec:rq3}
\begin{figure}[!t]
\centering
\includegraphics[trim={0bp 1.0bp 0bp 0.35bp},clip,width=0.95\linewidth]{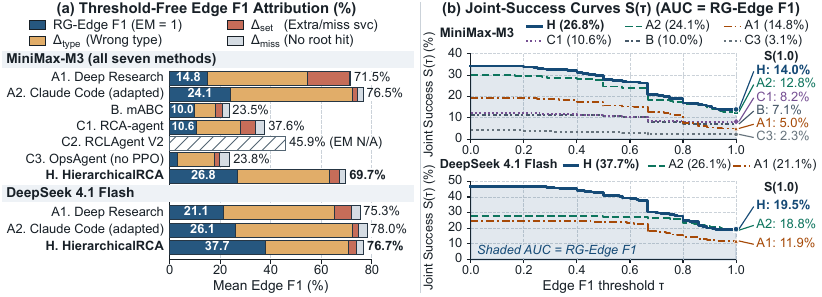}
\caption{Joint diagnostic evaluation ($N_p=437$): (a) Edge F1 decomposition by root outcome; (b) joint-success curves $S(\tau)$ (area $=$ RG-Edge F1).}
\Description{Two-panel figure. The left panel shows horizontal stacked bars decomposing mean Edge F1 into four exact additive segments: RG-Edge F1 for exact roots, wrong fault type, extra or missing root services, and no root hit, for six methods on MiniMax-M3 and three on DeepSeek 4.1 Flash. The hatched RCLAgent V2 bar shows only mean Edge F1. The right panel shows empirical joint-success step curves S(tau) across Edge F1 thresholds for both backbones. On MiniMax-M3, HierarchicalRCA stays at or above all five typed baselines across the entire interval from 0 to 1. On DeepSeek 4.1 Flash, HierarchicalRCA leads both general-purpose agents across low, intermediate, and exact full-graph thresholds, achieving an area under the curve of 37.7 percent versus 26.1 percent for Claude Code and 21.1 percent for Deep Research.}
\label{fig:rq3-joint}
\end{figure}

\looseness=-1 On 437 cascading incidents, we decompose mean Edge F1 and trace joint success across thresholds (Section~\ref{sec:eval-scoring}, Equations~\ref{eq:rg-decomposition}--\ref{eq:auc-identity}). Figure~\ref{fig:rq3-joint} covers all seven methods on MiniMax-M3 and DR, CC, and \system\ on DeepSeek~4.1 Flash. RCLAgent~V2 lacks fault types, so only its un-gated Edge F1 is shown. Table~\ref{tab:joint} extends the comparison of DR, CC, and \system\ to all four backbones.

\begin{table}[!t]
\centering
\caption{Wrong-root Edge F1 decomposition across four backbones (\%). Bold marks the lowest $\rho_{\mathrm{wrong}}$.}
\label{tab:joint}
\label{tab:trap-anatomy}
\begingroup
\footnotesize
\setlength{\tabcolsep}{0pt}
\setlength{\aboverulesep}{.2ex}
\setlength{\belowrulesep}{.3ex}
\begin{tabular}{@{}w{l}{.106\linewidth}*{3}{w{c}{.070\linewidth}}@{\hspace{.018\linewidth}}*{3}{w{c}{.070\linewidth}}@{\hspace{.018\linewidth}}*{3}{w{c}{.070\linewidth}}@{\hspace{.018\linewidth}}*{3}{w{c}{.070\linewidth}}@{}}
\toprule
\multirow{2}{*}[-.3ex]{Metric} & \multicolumn{3}{c@{\hspace{.018\linewidth}}}{\textbf{DeepSeek 4.1 Flash}}
 & \multicolumn{3}{c@{\hspace{.018\linewidth}}}{\textbf{MiniMax-M3.1-Flash}}
 & \multicolumn{3}{c@{\hspace{.018\linewidth}}}{\textbf{MiniMax-M3}}
 & \multicolumn{3}{c@{}}{\textbf{GLM-5.3-Flash}}\\
\cmidrule(r{.018\linewidth}){2-4}\cmidrule(r{.018\linewidth}){5-7}\cmidrule(r{.018\linewidth}){8-10}\cmidrule{11-13}
 & DR & CC & H & DR & CC & H & DR & CC & H & DR & CC & H\\
\midrule
$\Delta$\metrichead{EF1} & 54.12 & 51.91 & 39.00 & 56.73 & 43.46 & 46.15 & 56.76 & 52.45 & 42.89 & 43.12 & 57.13 & 39.87\\
$\rho_{\mathrm{wrong}}\,\downarrow$ & 71.91 & 66.53 & \textbf{50.83} & 73.06 & 66.83 & \textbf{63.84} & 79.34 & 68.56 & \textbf{61.58} & 66.81 & 71.41 & \textbf{58.63}\\
\cmidrule{1-13}
$\Delta_{\mathrm{type}}$ & 43.86 & 46.34 & 33.12 & 43.58 & 38.74 & 38.10 & 39.72 & 48.14 & 36.39 & 22.65 & 47.63 & 31.05\\
$\Delta_{\mathrm{set}}$ & 7.04 & 2.26 & 3.11 & 10.58 & 2.84 & 5.36 & 16.42 & 1.96 & 4.10 & 16.51 & 6.38 & 6.27\\
$\Delta_{\mathrm{miss}}$ & 3.21 & 3.31 & 2.77 & 2.57 & 1.88 & 2.69 & 0.62 & 2.36 & 2.40 & 3.95 & 3.12 & 2.55\\
\bottomrule
\end{tabular}
\endgroup
\end{table}

\textbf{How much conventional Edge F1 comes from wrong roots?}
\looseness=-1 Across every typed method and backbone in Figure~\ref{fig:rq3-joint}(a) and Table~\ref{tab:joint}, more than half of conventional Edge F1 comes from misdiagnosed incidents. General-purpose agents earn 66.53\%--79.34\% ($\rho_{\mathrm{wrong}}$) of their un-gated score when the root diagnosis is wrong. \system\ lowers $\rho_{\mathrm{wrong}}$ on every backbone to 50.83\%--63.84\%, while still winning RG-Edge F1 across all four models. It cuts $\rho_{\mathrm{wrong}}$ by 2.99--15.70 points below CC and 8.18--21.08 points below DR. On MiniMax-M3 (Figure~\ref{fig:rq3-joint}(a), Table~\ref{tab:main}), it outperforms domain-specific agents by 2.5$\times$--8.5$\times$ in RG-Edge F1 (26.76\%). Although mABC shows a lower $\rho_{\mathrm{wrong}}$ (57.42\%, from $\overline{E}=23.45\%$ and 9.99\% RG-Edge F1 in Table~\ref{tab:main}), that stems from very sparse graphs and yields less than two-fifths of \system's root-gated score. Crucially, this gap does not merely reflect low EM. Even on misdiagnosed incidents ($\mathrm{EM}=0$), general-purpose agents still average 57.21\%--76.82\% Edge F1, and \system\ averages 64.29\%--73.78\%. Even when a method recovers the exact graph ($\mathrm{Edge\ F1}=1.0$), its root diagnosis remains wrong in 47.37\%--81.03\% of cases. On DeepSeek~4.1 Flash, for instance, this error rate reaches 63.89\% for DR, 59.00\% for CC, and 49.10\% for \system. Conventional graph overlap must therefore be evaluated alongside root-gated scores.

\textbf{Which root errors drive wrong-root graph credit?}
\looseness=-1 Across backbones, finding the exact root services but mislabeling the fault type ($\Delta_{\mathrm{type}}$ in Equation~\ref{eq:delta-anatomy}) accounts for 77.9\%--91.8\% of wrong-root Edge F1 for both CC and \system. Agents often follow anomalies to the right services yet misclassify the underlying fault type. Because L2 Agents independently verify each origin and fault type before the Synthesis Agent merges paths, \system\ lowers $\Delta_{\mathrm{type}}$ below CC on all four backbones (by 16.58 points on GLM-5.3-Flash and 13.22 on DeepSeek~4.1 Flash). Its $\Delta_{\mathrm{set}}$ stays below DR's (3.11--6.27 vs.\ 7.04--16.51 points), and missing every required service ($\Delta_{\mathrm{miss}}$) adds only 2.40--2.77 points.

\textbf{Joint success across all graph-quality thresholds.}
\looseness=-1 On MiniMax-M3, \system\ matches or exceeds all five typed baselines at every threshold (Figure~\ref{fig:rq3-joint}(b), Equation~\ref{eq:auc-identity}). At exact graph recovery ($\tau=1.0$), joint success reaches 14.0\%, versus 12.8\% for CC, 5.0\% for DR, and 2.3\%--8.2\% for domain-specific agents. On DeepSeek~4.1 Flash, \system\ leads by a wide margin at low and intermediate thresholds and also leads at $\tau=1.0$ (19.5\% vs.\ 18.8\% for CC and 11.9\% for DR). Its curve has the largest area (37.73\% RG-Edge F1 vs.\ 26.11\% for CC and 21.14\% for DR). Joint success declines as $\tau$ rises, highlighting the difficulty of recovering both roots and edges exactly.

\subsection{RQ4: Architectural Mechanisms and Topology Controls}
\label{sec:rq4}
\looseness=-1 Table~\ref{tab:ablation} examines the three propagation errors in Figure~\ref{fig:motivation}(b)--(c) on GLM-5.3-Flash. We disable coverage maintenance and independent L2 review separately under the same investigation budget and compare \system\ with two deterministic call-graph rules. Each panel reports the target error, graph recovery, and joint accuracy (Section~\ref{sec:eval-scoring}). Panels~(a)--(b) require exact root services and fault types for root-gated scores. Panel~(c) gates on exact services because the rules omit types.

\begin{table}[!t]
\centering
\caption{Ablations and topology controls on GLM-5.3-Flash (\%, except mean predicted edges $|\predicted{E}|$).}
\label{tab:ablation}
\label{tab:topology}
\begingroup
\footnotesize
\setlength{\tabcolsep}{0pt}
\setlength{\aboverulesep}{.2ex}
\setlength{\belowrulesep}{.3ex}
\noindent\makebox[\linewidth][l]{\textbf{(a) Coverage maintenance ablation (Challenge 1: parallel-branch coverage)}}\par\nobreak\smallskip
\begin{tabular}{@{}w{l}{.35\linewidth}*{5}{w{c}{.13\linewidth}}@{}}
\toprule
Condition & Miss $\downarrow$ & PR $\uparrow$ & \metrichead{Edge F1 $\uparrow$} & \metrichead{RG-NF1 $\uparrow$} & \metrichead{RG-EF1 $\uparrow$}\\
\midrule
Full \system & \textbf{71.47} & \textbf{78.03} & \textbf{68.00} & \textbf{32.45} & \textbf{28.13}\\
w/o Coverage Maintenance & 93.37 & 49.89 & 45.31 & 27.73 & 18.51\\
\bottomrule
\end{tabular}
\par\medskip
\noindent\makebox[\linewidth][l]{\textbf{(b) Independent L2 Agent review ablation (Challenge 2: propagation direction and typed reachability)}}\par\nobreak\smallskip
\begin{tabular}{@{}w{l}{.35\linewidth}*{5}{w{c}{.13\linewidth}}@{}}
\toprule
Condition & DirErr $\downarrow$ & PR\textsuperscript{HIT} $\uparrow$ & \metrichead{Edge F1 $\uparrow$} & \metrichead{RG-NF1 $\uparrow$} & \metrichead{RG-EF1 $\uparrow$}\\
\midrule
Full \system & \textbf{4.25} & \textbf{36.84} & \textbf{68.00} & \textbf{32.45} & \textbf{28.13}\\
w/o L2 Agent & 8.37 & 25.63 & 50.14 & 28.77 & 20.39\\
\bottomrule
\end{tabular}
\par\medskip
\noindent\makebox[\linewidth][l]{\textbf{(c) Deterministic call-graph expansion (Challenge 1: intermediate-hop recovery)}}\par\nobreak\smallskip
\begin{tabular}{@{}w{l}{.35\linewidth}*{5}{w{c}{.13\linewidth}}@{}}
\toprule
Condition & Skip $\downarrow$ & $|\predicted{E}|$ & \metrichead{Edge F1 $\uparrow$} & \metrichead{RG-NF1\textsubscript{svc} $\uparrow$} & \metrichead{RG-EF1\textsubscript{svc} $\uparrow$}\\
\midrule
Full \system & \textbf{0.55} & 2.91 & \textbf{68.00} & \textbf{67.82} & \textbf{59.18}\\
Seed One-hop & 4.64 & 3.90 & 54.10 & 28.60 & 22.51\\
Seed Bounded Paths & 4.24 & 3.77 & 61.66 & 30.82 & 26.29\\
\bottomrule
\end{tabular}
\endgroup
\end{table}

\textbf{Parallel-branch coverage (Table~\ref{tab:ablation}(a)).}
\looseness=-1 We disable persistent branch tracking ($\frontier_r$), Meta Agent follow-ups, and Synthesis Agent requests to reopen investigations. L1 Agents can still fork paths initially, and L2 Agent review stays active. A single path satisfies PR even if the \emph{worker} branch is missing (Figure~\ref{fig:motivation}). We therefore measure \emph{branch omission} (Miss), the fraction of services with multiple outgoing reference edges for which at least one is missing. Coverage maintenance raises fully recovered branch points from 23 to 99 of 347 ($4.3\times$ under this strict all-or-nothing criterion), cutting Miss from 93.37\% to 71.47\%. It lifts PR by 28.14 points, Edge F1 by 22.69, RG-NF1 by 4.72, and RG-EF1 by 9.62.

\textbf{Independent L2 review (Table~\ref{tab:ablation}(b)).}
Without L2 Agent review, L1 Agents submit paths and claims directly to the Meta Agent. For reference-linked service pairs, the \emph{direction error rate} (DirErr) is the fraction of predicted edges reversing an annotated relation, scoring each direction separately. Removing the L2 Agent nearly doubles DirErr from 4.25\% to 8.37\%, with increases across all three systems. Of 530 pairs reported by both runs with a unique reference direction, \system\ correctly orients 34 that the ablated variant reverses, versus only 8 in reverse. Without the L2 Agent, PR\textsuperscript{HIT} falls from 36.84\% to 25.63\%, Edge F1 drops by 17.86 points, RG-NF1 by 3.68, and RG-EF1 by 7.74.

\textbf{Propagation recovery with correct roots and prefix continuity.}
\looseness=-1 Do these gains persist when all three configurations identify the exact roots? On the 80 propagation incidents where all three recover the exact root services and fault types, \system\ reaches 74.76\% Edge F1, compared with 45.88\% without coverage maintenance and 57.35\% without L2 review. We also replay synthesis on identical first-round investigation records to verify prefix continuity (Equation~\ref{eq:prefix}): enforcing the rule eliminates all 11 missing-prefix edges across 10 incidents (from 2.03\% of 542 eligible edges down to 0.00\% of 537), while keeping root-cause accuracy identical on all ten affected incidents (10/10).

\textbf{Beyond call-graph reversal (Table~\ref{tab:ablation}(c)).}
Both controls reverse observed calls from the same first-round Seed candidates as \system. \emph{Seed One-hop} links candidates to direct callers. \emph{Seed Bounded Paths} keeps all shortest paths of up to eight hops from candidates to Seed-identified symptoms. The \emph{shortcut rate} (Skip) is the fraction of predicted edges that bypass intermediate services without a direct reference edge, such as \emph{payment}$\to$\emph{frontend} in Figure~\ref{fig:motivation}. \system\ cuts Skip to 0.55\% (vs.\ 4.64\% and 4.24\%), predicts fewer edges, and achieves higher Edge F1. Iterative verification refines the initial root services, yielding gains of over 32 points on both RG-NF1\textsubscript{svc} and RG-EF1\textsubscript{svc}. Even on the 156 propagation incidents where all three identify the exact root services, \system\ and \emph{Seed Bounded Paths} predict nearly the same number of edges (389 vs.\ 387) but produce only 1 and 16 shortcuts, respectively.

\subsection{RQ5: Diagnostic Trajectories}
\label{sec:rq5}
\begin{figure}[!b]
\centering
\includegraphics[trim={0bp 1.5bp 0bp 0bp},clip,width=0.87\linewidth]{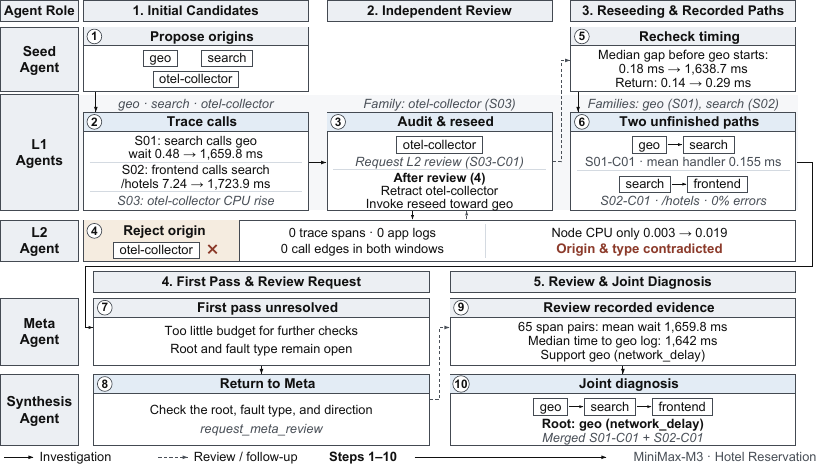}
\caption{Diagnostic trajectory for a Hotel Reservation incident on MiniMax-M3.}
\Description{The Seed Agent proposes geo, search, and otel-collector. An L2 Agent rejects CPU stress at otel-collector. A second timing check locates the delay before geo starts processing. Two L1 investigations reach their budget limits with both hops recorded. The first Meta pass leaves the cause open. At the Synthesis Agent's request, the Meta Agent reviews the spans and logs. The Synthesis Agent reports network delay at geo and reconstructs the path from geo through search to frontend.}
\label{fig:rq5-trajectory}
\end{figure}

\textbf{Why rule out \emph{otel-collector}?}
In Figure~\ref{fig:rq5-trajectory} (Steps~1--6), \texttt{/hotels} latency rose from 7.24 to 1,723.9\,ms with no errors.
L1 Agents checked the Seed Agent's three candidates (\emph{geo}, \emph{search}, and \emph{otel-collector}) in parallel, tracing how \emph{frontend} waited on \emph{search} and \emph{search} waited on \emph{geo}.
The L2 Agent found no spans, logs, or call edges for \emph{otel-collector} in either window---placing it off the request path---and saw its CPU peak three minutes after the slowdown began.
The L2 Agent rejected CPU stress, so the L1 Agent dropped that branch and asked the Seed Agent to recheck \emph{geo}.
That recheck showed the median gap from \emph{search}'s call to \emph{geo}'s processing start rose from 0.18 to 1,638.7\,ms.

\begin{figure}[!t]
\centering
\includegraphics[trim={0bp 1.5bp 0bp 1.0bp},clip,width=0.86\linewidth]{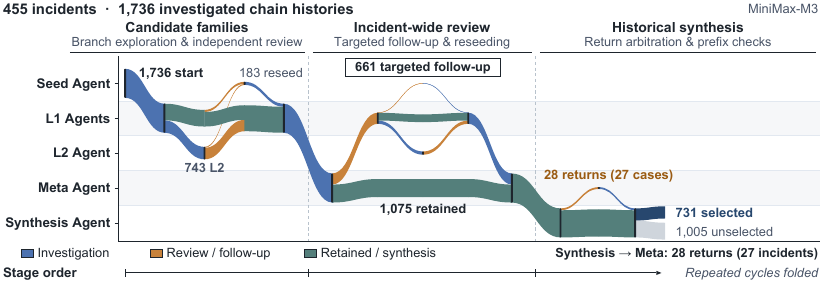}
\caption{Investigation histories on MiniMax-M3. We count each chain once across all its revisions.}
\Description{Of 1,736 investigated chain histories across 455 MiniMax-M3 incidents, 743 undergo pre-Meta L2 review and 183 trigger pre-Meta reseeding. After Meta's initial assessment, 661 histories receive targeted follow-up (328 selected) and 1,075 are retained without follow-up (403 selected). Synthesis invokes 28 returns to Meta across 27 incidents, ultimately selecting 731 histories and leaving 1,005 unselected.}
\label{fig:rq5-global}
\end{figure}

\textbf{Where did the delay occur?}
The L1 Agents for \emph{geo} and \emph{search} each recorded one hop before hitting their call limits.
The Meta Agent's first review left the cause unresolved (Figure~\ref{fig:rq5-trajectory}, Steps~7--10), so the Synthesis Agent asked it to review the timing records.
Across 65 client--server span pairs, \emph{search} waited 1,659.8\,ms on average while \emph{geo}'s processing averaged just 0.155\,ms, and the median time from the call to a \emph{geo} log entry reached 1,642\,ms.
Because most of the wait preceded processing, the Meta Agent supported a network delay at \emph{geo}.
The Synthesis Agent then finalized that diagnosis (EM~$=1$) and joined the recorded hops into \emph{geo}$\to$\emph{search}$\to$\emph{frontend} (Edge F1~$=1.00$).

\textbf{Which investigations informed the final diagnosis?}
Figure~\ref{fig:rq5-global} tracks 1,736 path chains across 455 MiniMax-M3 incidents.
Before the Meta Agent's first assessment, L2 Agents reviewed 743 chains and 183 triggered reseeding.
The Meta Agent then selected chains for follow-up, while the Synthesis Agent chose which records supported each root or edge, returning to the Meta Agent 28 times across 27 incidents to settle open questions.
Final diagnoses drew on 328 of 661 chains with follow-up (49.6\%) and 403 of 1,075 without it (37.5\%).
Follow-up raised the selection rate, yet retained chains without follow-up still supplied over half of all 731 selected histories---confirming the value of both targeted follow-up and preserving the full archive.

\section{Related Work}
\label{sec:related}

\textit{Graph-based diagnosis and propagation reconstruction.}
Graphs support two related goals in RCA. For root localization, Chain-of-Event learns weighted event causal graphs~\cite{yao2024coe}, MetaRCA builds local diagnostic graphs from reusable causal knowledge~\cite{liang2026metarca}, and TORAI fuses multiple telemetry sources when call graphs are incomplete~\cite{pham2026torai}. For propagation analysis, the paths themselves explain the incident. ErrorPrism traces function-level error paths via static analysis and LLM-guided search~\cite{pu2025errorprism}, while ProAlert validates fault paths to group related alerts~\cite{chen2025proalert}. At the service level, LagRCA traces subgraphs from time-lagged correlations~\cite{zhang2026lagrca}, and TCRCA pairs topology-guided causal inference with anomaly-aware path search~\cite{li2026tcrca}. Unlike these methods, \system\ actively revises service-level propagation graphs during investigation, dropping a refuted hop while preserving earlier supported hops and parallel branches.

\textit{LLM agents for operational diagnosis.}
Recent multi-agent frameworks organize investigation by service topology, telemetry modality, or reasoning state---such as GALA~\cite{tian2026gala}, AMER-RCL~\cite{zhang2026amerrcl}, OpsLens~\cite{huang2026opslens}, and Graph of States~\cite{luo2026gos}. Our evaluated domain-specific baselines similarly combine specialist roles or recursive search over telemetry (mABC~\cite{zhang2024mabc}, RCA-agent~\cite{xu2025openrca}, RCLAgent~V2~\cite{zhang2026rclagent}, and OpsAgent~\cite{luo2026opsagent}). Three recent designs are especially close to ours. RCAFlow translates troubleshooting workflows into behavior-tree task plans and uses Git-style branching to isolate execution paths~\cite{gao2026rcaflow}. SpecRCA separates hypothesis drafting from parallel root-cause verification~\cite{zhang2026specrca}. DiagGuard adds grounding and verification checks around localization agents to catch evidence-handling errors~\cite{lu2026trajectory}. In contrast, \system\ requires no predefined workflow plans and attaches each independent L2 Agent review to a specific revision of a concrete propagation path. Each review audits the origin service, fault type, and every hop's impact direction separately. When new evidence alters a path, the L1 Agent and L2 Agent reassess the revised explanation while keeping unaffected branches and earlier verified hops intact for the Synthesis Agent (Figure~\ref{fig:rq5-trajectory}).

\textit{Process-aware RCA evaluation.}
Early benchmarks---including OpenRCA~1.0, RCAEval, AIOpsLab, RCABench, and AIOps2025 (Table~\ref{tab:data}(a))---focus on root localization without verified service-level propagation graphs~\cite{xu2025openrca,pham2025rcaeval,chen2025aiopslab,fang2026rethinking,cai2026multidataset}. Recent studies show why outcome-only scoring falls short: simplified setups can overstate localization accuracy~\cite{fang2026rethinking}, and trajectory analyses expose omitted evidence, misinterpretations, and unsupported inferences~\cite{lu2026trajectory}. To evaluate reasoning processes directly, Cai et al.\ pair AIOps2025 with RCA100, adding causal chains and step-wise evidence scoring~\cite{cai2026multidataset}. OpenRCA~2.0 further supplies verified service-level propagation graphs and Path Reachability across multi-system incidents~\cite{fang2026openrca2,openrca2dataset}. Complementary to these benchmarks, our root-gated metrics (RG-Node F1 and RG-Edge F1) directly isolate how much conventional graph overlap comes from exact versus incorrect root diagnoses.

\section{Threats to Validity}
\label{sec:discussion}

\textit{Construct validity.}
Actionable remediation depends on both the faulty service and its fault type: network delay and slow processing at \emph{geo} share one path yet demand different fixes (Figure~\ref{fig:rq5-trajectory}).
Under a relaxed service-only gate---adding $\Delta_{\mathrm{type}}$ back to RG-Edge F1 (Equation~\ref{eq:delta-anatomy})---general-purpose agents can slightly edge ahead on graph overlap via broader recall, whereas once the fault type must also be exact, \system\ leads on all four backbones (Table~\ref{tab:models}(a)).
Likewise, SQL Exec checks that cited queries return telemetry rather than running live interventions, so separating competing causes relies on cross-modal checks (Figure~\ref{fig:rq5-trajectory}), standard for observational RCA.

\textit{Internal validity.}
Comparing heterogeneous agents under a shared 200-model and 400-tool call cap cannot equalize exact token cost or latency, and inferring edges for the three root-focused baselines without extra queries may limit their graph recall.
We keep those adapters query-free to preserve each baseline's native diagnosis within the shared budget, and pair them with native-graph baselines (mABC, DR, and CC) so our findings do not rest on adapters alone.
In RQ4 (Section~\ref{sec:rq4}), disabling coverage maintenance or independent L2 Agent review changes what telemetry agents query next, so end-to-end scores reflect both the module and the resulting search path.
To confirm graph gains do not just come from solving more roots, we compare the 80 cases reported there where all three variants find exact roots; \system\ still leads in Edge F1.
For Equation~\ref{eq:prefix}'s prefix rule, replaying the Synthesis Agent on identical records directly isolates its effect.

\textit{External validity.}
OpenRCA~2.0 is the only public benchmark with verified service-level propagation graphs across three microservice architectures.
Its controlled fault injection and single-root majority (18 of 455 incidents require multiple active roots) reflect benchmark scope, while domain-specific baselines run on MiniMax-M3 alongside four backbones for general-purpose agents.
Finally, LLM nondeterminism and provider updates can cause modest run-to-run variance.

\section{Conclusion}
\label{sec:conclusion}

Locating a faulty service alone leaves parallel branches unexplained, whereas tracing affected services can still misidentify the underlying fault. We presented \system, a hierarchical multi-agent framework that solves root-cause diagnosis and propagation reconstruction together. A Seed Agent and parallel L1 Agents explore candidate branches, while independent L2 Agents audit each origin, fault type, and impact direction. The Meta Agent directs follow-ups across families, and the Synthesis Agent assembles complete paths backed by replayable SQL. To measure both tasks fairly, we introduced Root-Gated Node F1 and Edge F1, crediting graph overlap only when the full root diagnosis is exact. Across 455 incidents from three systems and four backbones, misdiagnosed incidents drive over half of conventional Edge F1 for every method. \system\ leads both general-purpose agents on every backbone, reaching 47.91\% EM, 37.73\% RG-Edge F1, and 99.84\% SQL executability on DeepSeek~4.1 Flash. On MiniMax-M3, it also more than doubles the strongest domain-specific baselines in EM and RG-Edge F1. Ablations on GLM-5.3-Flash confirm that coverage maintenance, independent L2 Agent review, and telemetry-grounded tracing cut branch omissions, direction errors, and shortcut edges while lifting RG-Edge F1 by 7.74--9.62 points. Together, hierarchical role separation and root-gated evaluation provide a reliable foundation for accurate, telemetry-grounded incident diagnosis.

\section*{Data Availability}
We use the public telemetry and labels from OpenRCA~2.0~\cite{fang2026openrca2,openrca2dataset}, exposing ground-truth labels only to the evaluator. Our replication package (workflows, baseline adapters, prompts, configurations, evaluation scripts, and recorded predictions) is available at \url{https://anonymous.4open.science/r/HierarchicalRCA-4243/}.

\bibliographystyle{ACM-Reference-Format}
\bibliography{references}
\end{document}